\pdfoutput=1
\documentclass[
 reprint,
 superscriptaddress,
 nofootinbib,
 nobibnotes,
 amsmath,
 amssymb,
 aps,
 prd,
 floatfix,
 longbibliography
]{revtex4-2}

\usepackage[T1]{fontenc}
\usepackage[utf8]{inputenc}
\usepackage{amsmath,amssymb,bm}
\usepackage{array}
\usepackage{graphicx}
\usepackage{dcolumn}
\usepackage{multirow}
\usepackage{xurl}
\newcommand{\tabcell}[2]{\parbox[t]{#1}{\raggedright #2}}
\usepackage{hyperref}
\usepackage{orcidlink}

\hypersetup{
    pdfnewwindow=true,    % links in new window
    colorlinks=true,      % false: boxed links; true: colored links
    linkcolor=black,       % color of internal links
    citecolor=black,       % color of links to bibliography
    filecolor=black,       % color of file links
    urlcolor=black         % color of external links
}

\def\apj{ApJ}
\def\aap{A\& A}

\def\apjs{ApJS}
\def\mnras{MNRAS}
\def\jcap{JCAP}

\def\prd{Phys. Rev. D}

\DeclareRobustCommand{\BTKPone}{\ensuremath{\mathrm{BT}_{k_p=1}}}
\DeclareRobustCommand{\BTKPten}{\ensuremath{\mathrm{BT}_{k_p=10}}}

\begin{document}

\title{Nonlinear Structure Formation with Enhanced Small-Scale Primordial Power Spectra}

\author{Haina Huang\orcidlink{0009-0004-4765-0358}}
\email[Contact author: ]{hhuan155@link.cuhk.edu.hk}
\affiliation{
 Department of Physics, The Chinese University of Hong Kong, Shatin, Hong Kong, China
}
\author{Tsang Keung Chan \orcidlink{0000-0003-2544-054X}}
\email[Contact author: ]{tsangkeungchan@cuhk.edu.hk}
\affiliation{
 Department of Physics, The Chinese University of Hong Kong, Shatin, Hong Kong, China
}
\author{Jianhao Wu \orcidlink{0009-0000-7431-7885}}
\email[Contact author: ]{jianhao.wu@wisc.edu}
\affiliation{
 Department of Physics, University of Wisconsin-Madison, Madison, WI, USA
}
\affiliation{
 Department of Physics, The Chinese University of Hong Kong, Shatin, Hong Kong, China
}

\date{\today}

% ===== Abstract ===== #
\begin{abstract}
The primordial power spectrum is well constrained on large scales but remains uncertain on small scales. We use dark-matter-only cosmological \(N\)-body simulations initialized with the same random phases to determine how enhanced small-scale power changes nonlinear structure formation. We compare a standard power-law (PL) model with two broken-power-law blue-tilted (BT) models whose spectra steepen above pivot wavenumbers \(k_p=1\) and \(10\,h\,{\rm Mpc}^{-1}\). We measure halo mass functions, halo bias, assembly histories, radial density profiles, concentration--mass relations, and nonlinear matter power spectra. Enhanced small-scale power increases the abundance of low-mass halos at high redshift, lowers the bias of fixed-mass halos at high redshift, shifts halo assembly earlier, and increases the concentrations of low-mass halos. The \(k_p=1\,h\,{\rm Mpc}^{-1}\) model also produces denser resolved inner halo profiles. These effects are stronger in the \(k_p=1\,h\,{\rm Mpc}^{-1}\) model than in the \(k_p=10\,h\,{\rm Mpc}^{-1}\) model and weaken toward higher halo masses and lower redshifts. The nonlinear matter power enhancement grows toward higher redshift and higher wavenumber. Published mass-function, concentration, and mass-assembly models reproduce the broad trends, but their agreement with the simulations varies with redshift and halo mass. These dark-matter-only simulations provide a reference for modeling small-scale primordial power probes with baryonic physics and observational selection.

\end{abstract}

\maketitle

\section{Introduction\label{intro}}
The standard \(\Lambda\)CDM model assumes cold dark matter, a cosmological constant, and a nearly scale-invariant primordial power spectrum, \(P_{\rm prim}(k)\propto k^{n_s}\) with \(n_s\simeq0.965\). This model agrees with measurements of the cosmic microwave background (CMB) \citep{Planck20CMB}, galaxy clustering \citep{Blanton17SDSSsurvey}, and the Lyman-\(\alpha\) forest \citep{Chabanier19LyalphaPS,Abolfathi18DR14}. However, the primordial power spectrum is less tightly constrained on scales much smaller than a megaparsec. Probes of these scales include CMB spectral distortions \citep{Chluba2012CMBSmallscalepowerspectrum}, satellite statistics and density profiles \citep{Wu25BT,Dekker25DwarfPPS,Esteban2024lumpyDM,Nadler2025enhanced}, strong-lensing flux-ratio and substructure measurements \citep{Gilman22SubgalacticPPS}, high-redshift galaxy counts \citep{Parashari23JWSTPPS,Hira24bluetilt}, ultra-compact minihalos \citep{Bringmann2026ultracompactminihaloonprimordialpowerspectrum}, and future 21-cm observations \citep{Munoz20SmallScale21cm}.

Previous studies have examined enhanced small-scale power using high-redshift cosmological simulations \citep{Hirano15BlueTiltedPPS,Inman23EnhancedSmallScaledarkage} and zoom-in simulations of Milky Way--mass environments \citep{Wu25BT,Nadler2025enhanced}. Few studies have compared the nonlinear evolution produced by different primordial spectra in the same cosmological volume.

Small-scale enhancements of the primordial power spectrum arise in several classes of early-universe models, including warm inflation \citep{Arya20WarmInflation}, axion models with curved field-space effects \citep{Sai26BlueTilt}, and multi-field or hybrid inflation models \citep{Linde94Hybridinflation,Wang24BTinflationtheory,Wang25HybridInflation}. A population of primordial black holes can also add small-scale matter power through an isocurvature component seeded by Poisson fluctuations \citep{Inman2019PBHBT}.

We use broken-power-law blue-tilted spectra to study how enhanced small-scale primordial power changes nonlinear structure formation. Here, ``blue-tilted'' (BT) refers specifically to a broken-power-law enhancement whose small-scale slope is steeper than the standard power-law (PL) slope, following previous small-scale-power studies \citep[e.g.,][]{Hirano15BlueTiltedPPS,Parashari23JWSTPPS,Hira24bluetilt,Tkac24BumpyPPS,deKruijf25DarkAges,Dekker25DwarfPPS,Wu25BT}.

We follow three dark-matter-only cosmological \(N\)-body models with matched initial phases to \(z=0\), comparing a standard power-law spectrum with two BT spectra. Sections~\ref{sec:theory} and \ref{sec:numerical} describe the spectra and simulations. In Sec.~\ref{sec:results}, we measure the halo mass function (HMF), halo bias, assembly histories, radial density profiles, concentrations, and the nonlinear matter power spectrum. We compare the measured mass functions, assembly histories, and concentrations directly against published analytic and extended Press--Schechter (EPS) models evaluated from each linear spectrum without refitting. Section~\ref{sec:discussion} discusses the physical trends, observational implications, and numerical limits.

\section{Power-Spectrum Models and Linear Matter Power}
\label{sec:theory}
\label{subsec:power_models}

In the PL model, the primordial power spectrum scales as \(P_{\rm prim}(k)\propto k^{n_s}\), where \(k\) is the comoving wavenumber and \(n_s\simeq0.965\) is the scalar spectral index \citep{Planck20CMB}.

We model small-scale enhancements with blue-tilted (BT) primordial power-spectrum models \citep[e.g.,][]{Hira24bluetilt,Dekker25DwarfPPS}. In these models, the spectrum follows the PL form up to \(k_p\) and becomes steeper above \(k_p\):
\begin{equation}
P_{\rm prim}^{\rm BT}(k)
\propto
\begin{cases}
k^{n_s}, & k \le k_p,\\[4pt]
k^{n_s}\left(k/k_p\right)^{m_s-n_s}, & k > k_p,
\end{cases}
\label{eq:bt_input_power}
\end{equation}
where \(k_p\) is the pivot wavenumber and \(m_s\) controls the high-\(k\) slope of the BT primordial power-spectrum model. This form reduces to the PL shape when \(m_s=n_s\), while \(m_s>n_s\) gives a blue-tilted enhancement above \(k_p\). The transfer function and normalization to the common \(\sigma_8\) target are applied when constructing the input linear matter spectrum at \(z_i=200\).

The corresponding linear matter power spectrum scales as
\begin{equation}
P_{\rm lin}(k,z) \propto P_{\rm prim}(k)\,T^2(k)\,D^2(z),
\label{eq:P_MD}
\end{equation}
where \(T(k)\) is the linear transfer function and \(D(z)\) is the linear growth factor.

Specifically, we compare PL with two BT models, \BTKPone{} (\(k_p=1\,h\,{\rm Mpc}^{-1}\)) and \BTKPten{} (\(k_p=10\,h\,{\rm Mpc}^{-1}\)), both with \(m_s=1.5\). The lower pivot in \BTKPone{} enhances power over a broader range of resolved wavenumbers than the higher pivot in \BTKPten{}.

To estimate the halo mass scale associated with each pivot, we follow \citet{Wu25BT} and define a comoving Lagrangian radius \(r_l=\pi/k_p\). The corresponding characteristic mass is
\begin{equation}
M_p=\frac{4\pi}{3}r_l^3\rho_{{\rm crit},0}\Omega_{\rm m}.
\label{eq:pivot_mass}
\end{equation}
Here, \(\rho_{{\rm crit},0}\) is the present-day critical density and \(\Omega_{\rm m}\) is the present-day matter density parameter. For our cosmology, \(k_p=1\) and \(10\,h\,{\rm Mpc}^{-1}\) give \(M_p=1.69\times10^{13}\) and \(1.69\times10^{10}\,M_\odot\), respectively. The \BTKPone{} choice enhances linear power by \(\sim80\%\)--\(137\%\) at \(k=3\)--\(5\,h\,{\rm Mpc}^{-1}\), exceeding current Lyman-\(\alpha\) forest constraints (see \cite{Wu26Lensing}). Therefore, \BTKPone{} only serves as a strong-perturbation example to isolate physical trends and test analytic models. In contrast, \BTKPten{} restricts the enhancement to subgalactic scales closer to current observational constraints, with an implicit high-\(k\) cutoff assumed beyond the simulated scale range.

\section{Numerical Methods}
\label{sec:numerical}

\subsection{Cosmological Parameters}
\label{subsec:cosmo_params}

All simulations use the Planck 2018 background cosmology \citep{Planck20CMB}, with present-day density parameters \(\Omega_{\rm m}=0.3153\), \(\Omega_{\rm b}=0.0493\), and \(\Omega_\Lambda=0.6847\); Hubble constant \(H_0=67.36\,{\rm km\,s^{-1}\,Mpc^{-1}}\) (\(h=0.6736\)); and scalar spectral index \(n_s=0.9649\). Both the PL and BT initial conditions are normalized to \(\sigma_8=0.8111\), the root-mean-square linear density contrast at \(z=0\) in spheres of radius \(8\,h^{-1}{\rm Mpc}\). Table~\ref{tab:simulation_parameters} lists the BT primordial-spectrum parameters (\(k_p\) and \(m_s\)) together with the simulation box and resolution settings.

\begin{table*}[t]
\caption{Parameters of the cosmological \(N\)-body simulations used in the main analysis. The \(k_p\) and \(m_s\) columns specify the primordial power-spectrum models (see Sec.~\ref{sec:theory}); \(N_{\rm p}\) is the particle number; \(L_{\rm box}\) is the comoving box length; \(m_{\rm DM}\) is the dark matter particle mass; and \(\epsilon_{\rm Pl}\) is the Plummer-equivalent softening length in physical kpc at \(z=0\) (fixed in comoving coordinates at high redshift and capped at this maximum physical value at low redshift). Within each box size, the three runs share the same initial random phases, with phase-inverted \(25\,h^{-1}{\rm Mpc}\) counterparts paired for the power-spectrum analysis (Secs.~\ref{sec:IC} and \ref{subsub:PS}). Additional PL simulations used for resolution and volume tests are described in Appendix~\ref{app:fof_hmf_resolution}.}
\label{tab:simulation_parameters}
\label{tab:Params_all_models}
\centering
\begin{ruledtabular}
\begin{tabular}{lcccccc}
Model & \(k_p\) & \(m_s\) & \(N_{\rm p}\) & \(L_{\rm box}\) & \(m_{\rm DM}\) & \(\epsilon_{\rm Pl}\) \\
 & \([h\,{\rm Mpc}^{-1}]\) & & & \([h^{-1}\,{\rm Mpc}]\) & \([h^{-1}M_\odot]\) & \([{\rm kpc}]\) \\
\colrule
PL & -- & -- & \(1024^3\) & 25 & \(1.27\times 10^6\) & 0.725 \\
\BTKPone{} & 1 & 1.5 & \(1024^3\) & 25 & \(1.27\times 10^6\) & 0.725 \\
\BTKPten{} & 10 & 1.5 & \(1024^3\) & 25 & \(1.27\times 10^6\) & 0.725 \\
\colrule
PL & -- & -- & \(1024^3\) & 256 & \(1.37\times 10^9\) & 7.42 \\
\BTKPone{} & 1 & 1.5 & \(1024^3\) & 256 & \(1.37\times 10^9\) & 7.42 \\
\BTKPten{} & 10 & 1.5 & \(1024^3\) & 256 & \(1.37\times 10^9\) & 7.42 \\
\end{tabular}
\end{ruledtabular}
\end{table*}

\subsection{Initial Conditions}\label{sec:IC}
We generate the initial conditions at \(z_i=200\) with \textsc{Music2-MonofonIC} \citep{Hahn2020MUSIC2monofonIC,Michaux2021MUSIC2monofonIC} using third-order Lagrangian perturbation theory (3LPT). PL uses the Eisenstein \& Hu transfer function \citep{Eisenstein1998}. For each BT model, we modify the transfer function above \(k_p\). Because the enhanced high-\(k\) tail slightly increases \(\sigma_8\), normalizing all models to the same \(\sigma_8=0.8111\) in \textsc{MonofonIC} lowers the large-scale (\(0.01\le k/(h\,{\rm Mpc}^{-1})\le0.1\)) linear power only negligibly relative to PL---by \(0.033\%\) for \BTKPone{} and \(9\times10^{-6}\%\) for \BTKPten{}---while keeping the PL (Eisenstein \& Hu) shape below \(k_p\).

Within each box size, the PL, \BTKPone{}, and \BTKPten{} runs share the same cosmology, numerical settings, and \textsc{MonofonIC} random seed, giving identical initial phases to suppress sample variance in PL--BT comparisons.

For the power-spectrum measurements (Sec.~\ref{subsub:PS}), we use phase-paired simulations following \citet{Pontzen2016Inverted}. Each pair consists of the original simulation and a counterpart with the initial linear density contrast reversed, \(\delta_{\rm inv}(\boldsymbol{x},z_i)=-\delta_{\rm orig}(\boldsymbol{x},z_i)\), equivalent to shifting every initial Fourier phase by \(\pi\) while keeping its amplitude. At each redshift, we take the arithmetic mean of their measured power spectra before forming the BT/PL ratios. Averaging cancels contributions that are odd under the reversal of the initial density field, reducing phase-dependent fluctuations in the power-spectrum comparison within the finite simulation volume. The halo measurements use the original simulations.

As an initial-condition consistency test, we compare the BT pivot scales with the particle-grid Nyquist wavenumber, \(k_{\rm Ny}=\pi N_{\rm side}/L_{\rm box}\), where \(N_{\rm side}\) is the number of particles along one dimension and \(L_{\rm box}\) is the comoving box length listed in Table~\ref{tab:simulation_parameters}. For the main \(25\,h^{-1}{\rm Mpc}\), \(1024^3\) runs, \(k_{\rm Ny}\simeq128.7\,h\,{\rm Mpc}^{-1}\). The two pivots, \(k_p=1\) and \(10\,h\,{\rm Mpc}^{-1}\), are therefore well below the grid Nyquist scale. In the \(256\,h^{-1}{\rm Mpc}\), \(1024^3\) runs used for large-scale halo bias, \(k_{\rm Ny}\simeq12.6\,h\,{\rm Mpc}^{-1}\) lies close to \(k_p=10\,h\,{\rm Mpc}^{-1}\), so only large-scale modes below that pivot are resolved. At \(z_i=200\), the dimensionless linear power \(\Delta^2(k,z_i)=k^3P_{\rm lin}(k,z_i)/(2\pi^2)\) stays below \(1.4\times10^{-2}\) (rms contrast \(\simeq0.12\)) for \(k\le k_{\rm Ny}\) even in \BTKPone{}, ensuring that the enhanced modes remain well within the linear regime for 3LPT initialization.

\begin{figure}[tbp]
    \centering
    \includegraphics[width=\columnwidth]{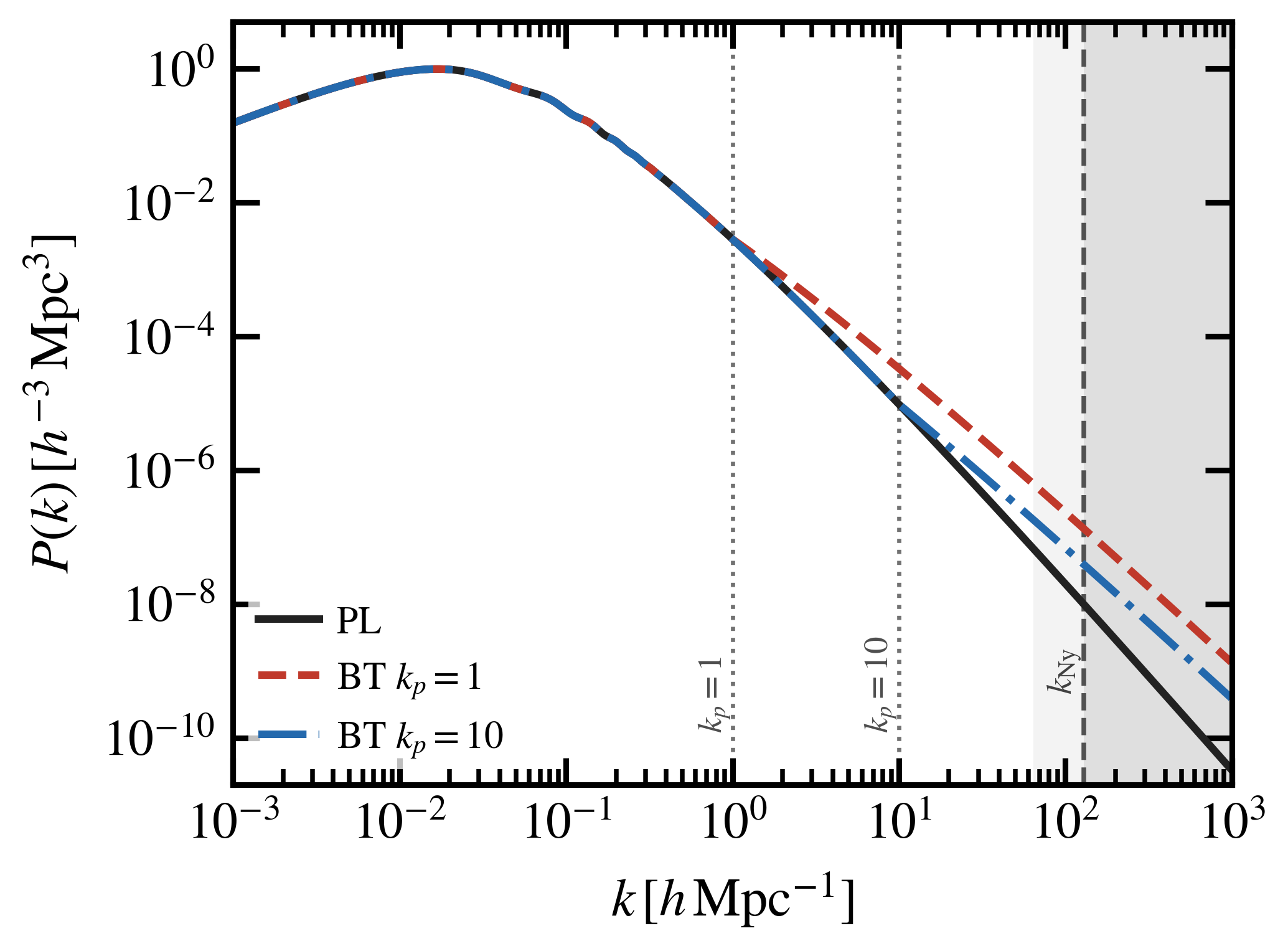}
    \caption{Input linear matter power spectra at \(z_i=200\) for the PL, \BTKPone{}, and \BTKPten{} initial conditions. Vertical dotted lines mark the pivots \(k_p=1\) and \(10\,h\,{\rm Mpc}^{-1}\), and the vertical dashed line marks the \(25\,h^{-1}{\rm Mpc}\), \(1024^3\) particle-grid Nyquist wavenumber \(k_{\rm Ny}\simeq129\,h\,{\rm Mpc}^{-1}\). The lighter gray region spans \(0.5k_{\rm Ny}\le k\le k_{\rm Ny}\) and the darker region marks modes beyond \(k_{\rm Ny}\).}
    \label{fig:power_spectrum_comparison}
\end{figure}

\subsection{Simulation Suite and Code}
\label{subsec:simulation_suite}
\label{subsec:Terminology}

We evolve the initial conditions with \textsc{SWIFT} \citep{Schaller2024SWIFT}\footnote{Publicly available at \url{https://swiftsim.com/}.}, which couples a fast multipole gravity solver \citep{Dehn00FMM} to a particle-mesh solver on large scales \citep{Hock88PM}.

Table~\ref{tab:simulation_parameters} summarizes the simulations used in the main analysis. Our primary comparison uses the \(25\,h^{-1}{\rm Mpc}\), \(1024^3\)-particle runs in Table~\ref{tab:simulation_parameters}, which supply the nonlinear matter power spectra (Figure~\ref{fig:power_spectra_ratio_z0}) and small-scale halo statistics. Note that particle masses in Table~\ref{tab:simulation_parameters} are listed in \(h^{-1}M_\odot\) (corresponding to \(1.89\times10^6\,M_\odot\) in the \(25\,h^{-1}{\rm Mpc}\) runs for \(h=0.6736\)), while halo masses and comoving number densities in the mass-function analysis are reported in \(M_\odot\) and \({\rm Mpc}^{-3}\), respectively.

For large-scale halo bias, we also run phase-matched \(256\,h^{-1}{\rm Mpc}\), \(1024^3\)-particle simulations of PL, \BTKPone{}, and \BTKPten{}; power-spectrum measurements from these larger boxes are included in the data release. Appendix~\ref{app:fof_hmf_resolution} describes the additional PL runs used for resolution and volume tests, and Appendix~\ref{app:trusted_ranges} (Table~\ref{tab:trusted_ranges}) summarizes the validity ranges used for quantitative statements.

\subsection{Halo Catalogs and Merger Trees}
\label{subsec:halo_catalogs}

\textsc{SWIFT} identifies friends-of-friends (FOF) groups \citep{Davis1985FOF} using a linking length of \(0.2\) times the mean interparticle separation. The total dark matter mass of each group is \(M_{\rm FOF}\). We identify bound objects associated with these groups with \textsc{HBT-HERONS} \citep{Victor25HBTHERONS}, keeping candidates with at least 20 particles.

\textsc{SOAP} \citep{McGibbon2025SOAP} measures spherical-overdensity (SO) properties around the most-bound \textsc{HBT-HERONS} particle. The mass within \(R_{200}\), the radius enclosing a mean density of \(200\rho_{\rm ref}(z)\), is
\begin{equation}
M_{200}=\frac{4\pi}{3}\,200\rho_{\rm ref}(z)R_{200}^3.
\end{equation}
The critical density \(\rho_{\rm crit}(z)\) defines \(M_{200c}\) and \(R_{200c}\), while the cosmic mean matter density \(\bar\rho_{\rm m}(z)\) defines \(M_{200m}\) and \(R_{200m}\). The corresponding \textsc{SOAP} catalog fields are \texttt{SO/200\_crit} and \texttt{SO/200\_mean}.

We describe halo structure with the Navarro--Frenk--White (NFW) density profile \citep{Navarro1996NFW,Navarro1997NFW},
\begin{equation}
\label{eq:nfw_profile}
\rho_{\rm NFW}(r)=
\frac{\rho_s}{(r/r_s)(1+r/r_s)^2},
\end{equation}
where \(r_s\) is the scale radius and \(\rho_s\) is the characteristic density. The \(200c\) concentration is \(c_{200c}=R_{200c}/r_s\).

For the radial profiles, we center each halo on its most-bound particle from the catalog and bin the dark matter in spherical shells. The \textsc{SOAP} values of \(M_{200m}\) and \(R_{200m}\) set the mass selection and radial scale.

The concentration analysis uses the \textsc{SOAP} \(c_{200c}\) value measured within \(R_{200c}\) centered on the most-bound-particle position supplied by \textsc{HBT-HERONS}. \textsc{SOAP} derives this concentration from the first radial moment of the mass distribution inside \(R_{200c}\), assuming an NFW profile. Particle radii smaller than the force-softening length are set to that length in this calculation.

\textsc{HBT-HERONS} constructs the merger trees by tracking bound particles between snapshots. Each object has a persistent \texttt{TrackId} and a link to its descendant. For the half-mass redshift and median FOF assembly histories, we follow the same \texttt{TrackId} backward through the snapshots. This sequence defines the main progenitor branch used in those measurements.

\section{Results}
\label{sec:results}

\subsection{Projection}
\begin{figure*}[tbp]
    \centering
    \includegraphics[width=\textwidth]{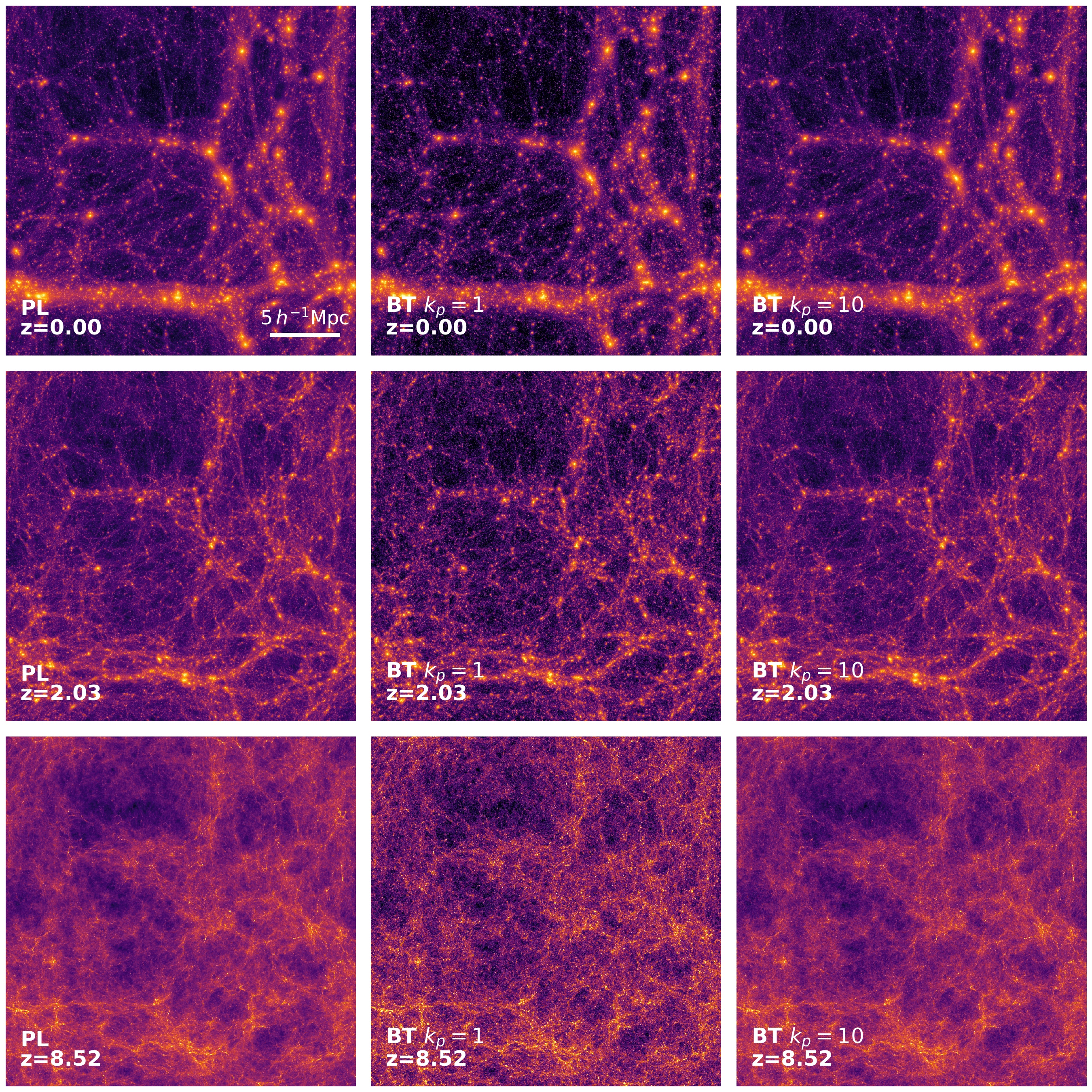}
    \caption{Projected dark matter density fields for the PL, \BTKPone{}, and \BTKPten{} simulations. Columns correspond to the three primordial power-spectrum models, and rows show \(z=0\), \(z=2.03\), and \(z=8.52\). All three \(25\,h^{-1}{\rm Mpc}\), \(1024^3\)-particle runs share identical initial phases, producing the same large-scale web across columns while \BTKPone{} shows the strongest small-scale clumping at \(z=8.52\). Each panel projects the full \(25\,h^{-1}{\rm Mpc}\) comoving box depth onto a \(1024^2\) grid using adaptive smoothing lengths (\(57\) neighbors) and displays \(\log_{10}(\Sigma_{\rm DM}/\bar{\Sigma}_{\rm DM})\), where \(\bar{\Sigma}_{\rm DM}\simeq1.47\times10^6\,M_\odot\,{\rm kpc}^{-2}\) is the comoving mean projected surface density; all three models within each redshift row share the same \texttt{inferno} color scale, and the white scale bar in the top-left panel indicates \(5\,h^{-1}{\rm Mpc}\) comoving.}
    \label{fig:dark_matter_comparison}
\end{figure*}

Figure~\ref{fig:dark_matter_comparison} compares the projected dark matter density fields at \(z=8.52\), \(2.03\), and \(0\). Because the three simulations share identical initial phases, the same large-scale cosmic web forms across all panels, while both BT runs, particularly \BTKPone{}, show stronger small-scale clumping at \(z=8.52\) that becomes visually less distinct by \(z=0\).

\subsection{Halo Mass Function\label{subsub:HMF}}

\begin{figure*}[tbp]
    \centering
    \includegraphics[width=\textwidth]{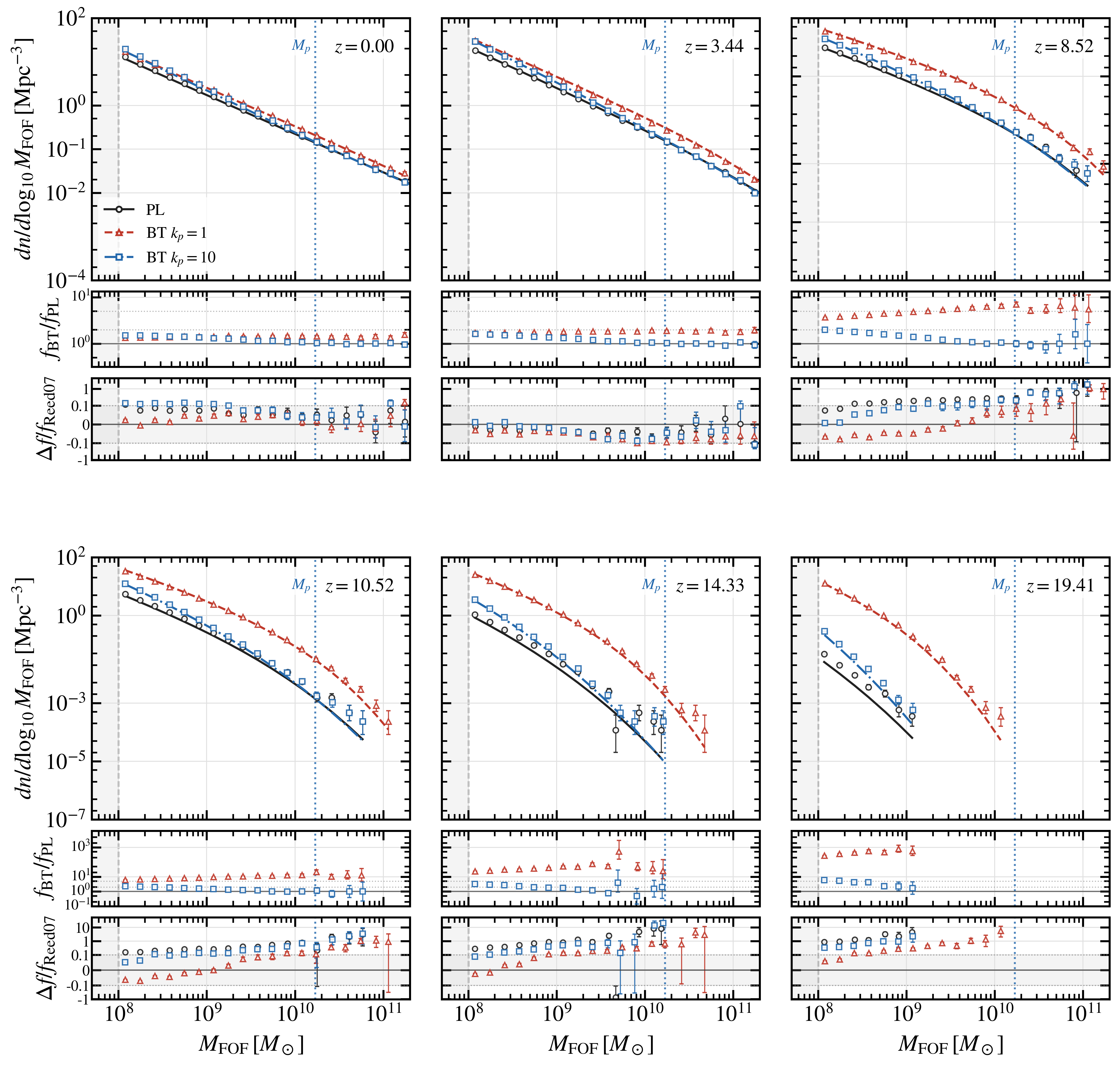}
    \caption{FOF halo mass functions for the PL, \BTKPone{}, and \BTKPten{} simulations at representative redshifts. Upper panels show the measured \(dn/d\log_{10} M_{\rm FOF}\) with asymmetric \(1\sigma\) Poisson error bars, together with the Reed07 FOF prediction computed separately from each model's linear matter power spectrum. Middle panels show \(\BTKPone/\mathrm{PL}\) and \(\BTKPten/\mathrm{PL}\) mass-function ratios with exact \(1\sigma\) Poisson-ratio error bars in the same FOF mass bins. Here \(f\equiv dn/d\log_{10}M_{\rm FOF}\). Bottom panels show \(\Delta f/f_{\rm Reed07}=(f_{\rm sim}-f_{\rm Reed07})/f_{\rm Reed07}\) with propagated asymmetric \(1\sigma\) Poisson error bars on a symmetric logarithmic scale with a linear interval for \(|\Delta f/f_{\rm Reed07}|\le0.1\) (horizontal gray band). The gray vertical band marks the plotted low-mass region below the catalog threshold \(M_{\rm FOF}=10^8\,M_\odot\) (roughly the 50-particle scale, extending toward the nominal 20-particle limit \(3.8\times10^7\,M_\odot\)). The blue vertical dotted line marks the characteristic pivot mass \(M_p=1.69\times10^{10}\,M_\odot\) for \BTKPten{} [Eq.~\eqref{eq:pivot_mass}]; the corresponding \BTKPone{} scale \(M_p=1.69\times10^{13}\,M_\odot\) lies above the plotted mass range.}
    \label{fig:mass_function}
\end{figure*}

Using the FOF groups defined in Sec.~\ref{subsec:halo_catalogs}, we measure the FOF halo mass function at representative snapshots from \(z=19.41\) to \(z=0\) (Figure~\ref{fig:mass_function}). Before binning, we correct each FOF mass for low-particle sampling bias using
\(M_{\rm corr}=M_{\rm FOF}[1-(M_{\rm FOF}/m_{\rm DM})^{-0.6}]\) \citep{Warren_2006,Lukic2007HMF}. We use logarithmic FOF mass bins of width \(\Delta\log_{10}M=1/6\) dex. The binned number density is \(dn/d\log_{10}M=N_{\rm h}/(V\,\Delta\log_{10}M)\), where \(V\) is the comoving simulation volume. For each non-empty bin, we plot the mean corrected halo mass \(\bar M=\sum_i M_{{\rm corr},i}/N_{\rm h}\) (where \(N_{\rm h}\) is the bin halo count) rather than the bin midpoint \citep{Lukic2007HMF}. The HMF error bars show exact asymmetric \(1\sigma\) Poisson confidence intervals. We compute the BT/PL ratios only in bins populated in both simulations and assign exact \(1\sigma\) Poisson-ratio intervals assuming independent counts (which gives a conservative counting-noise upper bound for phase-matched simulations whose bin counts are positively correlated).

We use the plotted catalog lower limit \(M_{\rm FOF}\ge10^8\,M_\odot\) listed in Table~\ref{tab:trusted_ranges}. Appendix~\ref{app:fof_hmf_resolution} tests this limit with lower-resolution PL runs and a larger PL box, showing sub-2\% agreement at \(z=0\) above the 50-particle scale of each comparison run and a \(7\)--\(19\%\) resolution suppression near 50 particles at \(z=8.52\). Quoted high-redshift BT/PL enhancement ratios above \(\sim10^9\,M_\odot\) (\(\gtrsim500\) particles) are well above this threshold.

\begin{figure*}[tbp]
    \centering
    \includegraphics[width=\textwidth]{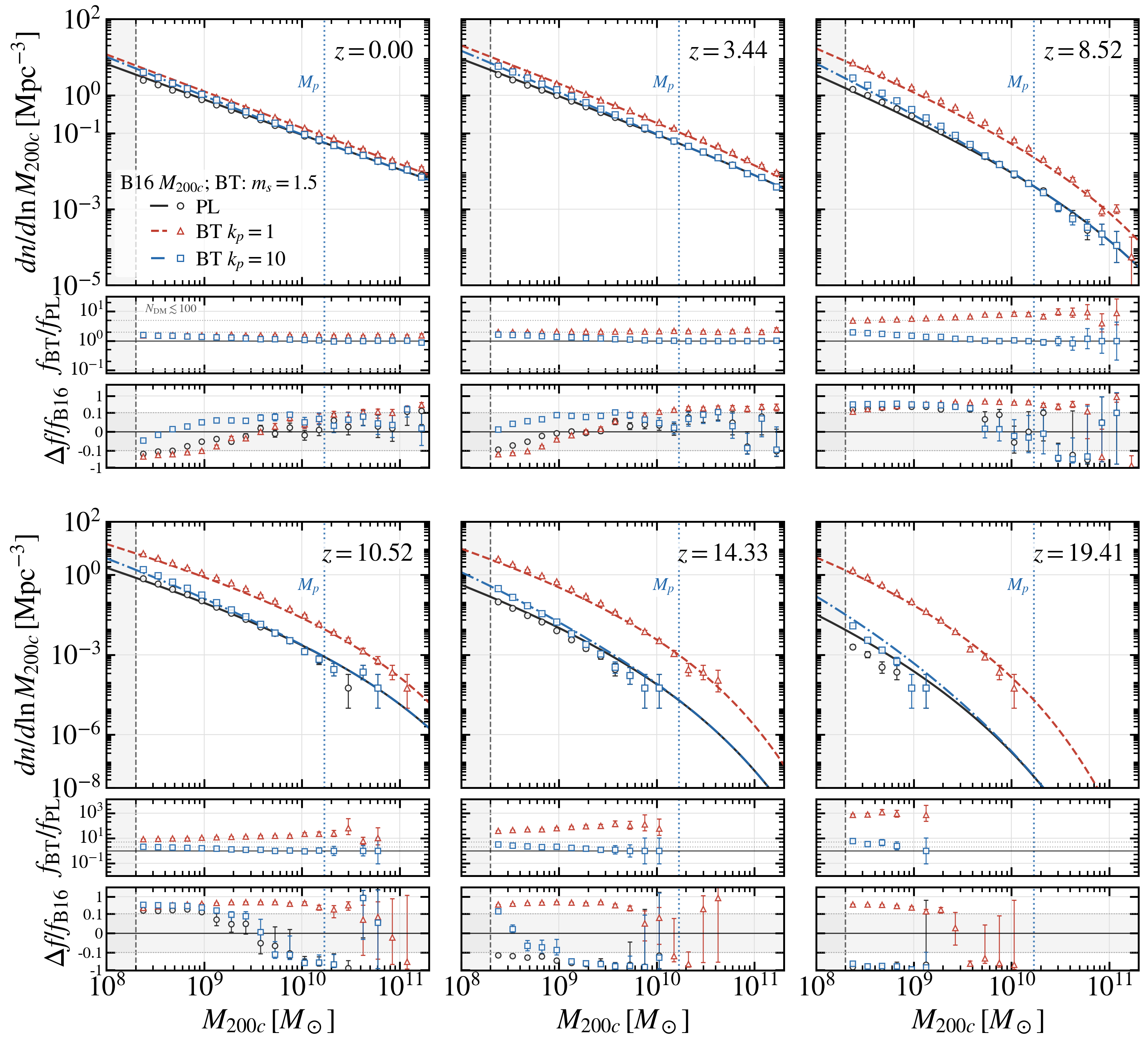}
    \caption{Spherical-overdensity halo mass function comparison using \(M_{200c}\) masses and the dark-matter-only B16 fitting function. Symbols show the measured \textsc{SOAP} \(M_{200c}\) mass functions for PL, \BTKPone{}, and \BTKPten{}, while lines show the corresponding B16 predictions evaluated with each model's linear matter power spectrum. Plotted bins require \(N_{\rm DM}\ge100\) and \(M_{200c}\ge2.0\times10^8\,M_\odot\) (gray vertical band marks lower masses). Middle panels show \(\BTKPone/\mathrm{PL}\) and \(\BTKPten/\mathrm{PL}\) mass-function ratios in the same \(M_{200c}\) bins. Here \(f\equiv dn/d\ln M_{200c}\). Bottom panels show \(\Delta f/f_{\rm B16}=(f_{\rm sim}-f_{\rm B16})/f_{\rm B16}\). Error bars show exact asymmetric \(1\sigma\) Poisson confidence intervals in the upper and bottom panels and exact \(1\sigma\) Poisson-ratio intervals in the middle BT/PL panels. These panels use a symmetric logarithmic scale covering \([-1,1]\) with a linear interval for \(|\Delta f/f_{\rm B16}|\le0.1\) (marked by the horizontal gray band and dotted lines). The blue vertical dotted line marks \(M_p=1.69\times10^{10}\,M_\odot\) for \BTKPten{} [Eq.~\eqref{eq:pivot_mass}], while \(M_p=1.69\times10^{13}\,M_\odot\) for \BTKPone{} lies above the plotted range.}
    \label{fig:m200c_bocquet16_hmf}
\end{figure*}

We compare the FOF measurements with the \citet{Reed_2007} (hereafter Reed07) mass function in Figure~\ref{fig:mass_function}. For the \textsc{SOAP} \(M_{200c}\) measurements, we use the dark-matter-only fit of \citet{Bocquet2016} (hereafter B16) in Figure~\ref{fig:m200c_bocquet16_hmf}. For both models, we compute the linear variance with a spherical top-hat filter applied to each model's linear matter power spectrum and use the published fit parameters.

Within the resolved mass range, both blue-tilted models increase the low-mass FOF abundance relative to PL, most strongly in \BTKPone{} and at high redshift, decreasing toward higher masses and lower redshifts. For \BTKPone{}, the abundance ratio relative to PL is \(4.81\)--\(6.55\) over \(M_{\rm FOF}\simeq1.2\times10^9\)--\(1.2\times10^{10}\,M_\odot\) at \(z=8.52\). By \(z=0\), the ratio over the same mass range falls to \(1.42\)--\(1.48\).

We also measure the halo mass function using the spherical-overdensity mass definition \(M_{200c}\). Here the logarithmic mass bins have width \(\Delta\log_{10}M_{200c}=0.15\) dex, and the plotted mass coordinate is the geometric bin center, \(M_{\rm cen}=\sqrt{M_{\rm low}M_{\rm high}}\), where \(M_{\rm low}\) and \(M_{\rm high}\) are the bin edges. We obtain \(dn/d\ln M_{200c}\) by dividing the halo count by the comoving volume and the natural-log bin width, \(\Delta\ln M_{200c}=0.15\ln 10\) (following the Reed07 \(dn/d\log_{10}M\) and B16 \(dn/d\ln M\) conventions, respectively). The simulation points are measured from the \textsc{SOAP} \texttt{SO/200\_crit} catalogs with a minimum of 100 dark matter particles per halo (central halos only, differing by \(\sim5\%\)--\(10\%\) from the distinct SO bias catalog in Sec.~\ref{subsec:halo_bias}). This threshold corresponds to \(M_{200c}\simeq1.9\times10^8\,M_\odot\) in the main runs, and plotted bins further require \(M_{200c}\ge2.0\times10^8\,M_\odot\). 

We measure the agreement using the median simulation-to-model ratio across mass bins above the mass limit and containing at least 20 halos. At \(z=0\) and \(z=3.44\), this median differs from unity by less than \(8\%\) for every model in both the Reed07 FOF and B16 \(M_{200c}\) comparisons, although individual B16 residuals show a mass-dependent tilt from \(\sim-20\%\) at low mass to \(\sim+25\%\) at high mass. At \(z=8.52\), the median differences increase to \(2\)--\(22\%\) for Reed07 and \(16\)--\(32\%\) for B16. At \(z=10.52\)--\(19.41\), the simulated abundances diverge strongly from both fits: they lie \(7\%\)--\(107\%\) above Reed07, while relative to B16 they fall \(14\%\)--\(67\%\) below the fit for PL and \BTKPten{} at \(z\ge14.33\) yet remain \(23\%\)--\(39\%\) above it for \BTKPone{}. Because B16 was calibrated on cluster-mass halos at \(z\le2\), comparisons at \(M_{200c}\sim10^8\)--\(10^{11}\,M_\odot\) and \(z\ge3.44\) involve substantial extrapolation.

Comparing the three simulated models at fixed redshift across halo mass highlights the role of the pivot scale \(M_p\) in both the FOF and \(M_{200c}\) mass functions (Figures~\ref{fig:mass_function} and \ref{fig:m200c_bocquet16_hmf}). Because \BTKPone{} has \(M_p=1.69\times10^{13}\,M_\odot\) above the plotted range, it exceeds PL across nearly all resolved masses at high redshift and only approaches PL near the high-mass end at \(z=0\). In contrast, \BTKPten{} closely tracks PL above its pivot mass \(M_p=1.69\times10^{10}\,M_\odot\) (remaining within a few percent of PL above \(\sim10^{10}\,M_\odot\)) and rises above PL only at lower masses (reaching \(1.21\)--\(2.29\) times PL across \(1.2\times10^8\)--\(3.8\times10^9\,M_\odot\) at \(z=8.52\)--\(10.52\)). Thus, at every redshift the simulated abundances follow \(\BTKPone{}>\BTKPten{}\ge\mathrm{PL}\). At high redshift, both the PL result and the BT/PL ratio depart from their respective analytic models. Over \(z=8.52\)--\(19.41\), the simulated excess relative to Reed07 is largest in PL (\(+21.5\%\) to \(+106.5\%\)) and smallest in \BTKPone{} (\(\mathrm{PL}>\BTKPten{}>\BTKPone{}\) in \(f_{\rm sim}/f_{\rm Reed07}\)), so Reed07 matches \(f_{\rm BT}/f_{\rm PL}\) within \(2\%\)--\(3\%\) at \(z=0\) and \(3.44\) but overpredicts \BTKPone{}/PL by \(18\%\)--\(47\%\) at \(z=8.52\)--\(19.41\). Larger deviations also occur in sparsely populated high-mass bins.

\subsection{Halo Bias\label{subsec:halo_bias}}

\begin{figure*}[tbp]
    \centering
    \includegraphics[width=\textwidth]{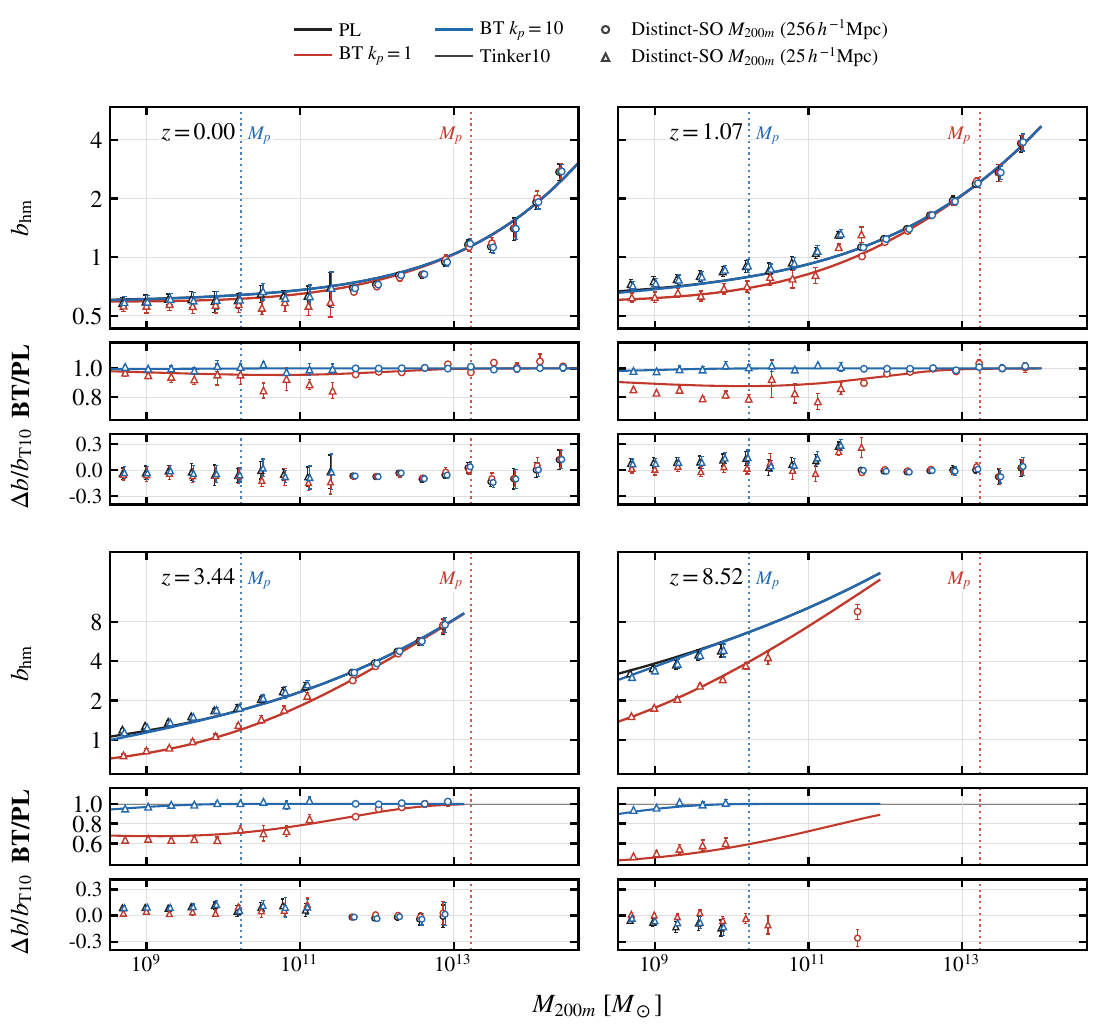}
    \caption{Halo bias of distinct spherical-overdensity (SO) \(M_{200m}\) halos at \(z=0\), \(1.07\), \(3.44\), and \(8.52\). Open circles show measurements from the \(256\,h^{-1}{\rm Mpc}\) boxes and open triangles show measurements from the \(25\,h^{-1}{\rm Mpc}\) boxes. Error bars show single-model 8-octant spatial jackknife uncertainties (omitting one octant of the simulation volume at a time). The upper panels show measured bias and the \citet{Tinker2010HaloBias} (T10) prediction. The middle panels show \(b_{\rm BT}/b_{\rm PL}\), with measured ratios at the centers of mass bins shared by BT and PL in the same box. The lower panels show \(\Delta b/b_{\rm T10}\equiv b_{\rm sim}/b_{\rm T10}-1\), with the T10 prediction evaluated at each bin's median mass (using small horizontal offsets between PL, \BTKPone{}, and \BTKPten{} in the upper and residual panels for legibility). Large-box points are included for all three models through \(z=3.44\), while at \(z=8.52\) only one \BTKPone{} bin in the \(256\,h^{-1}{\rm Mpc}\) box meets the \(\ge200\)-halo threshold. Vertical dotted blue and red lines mark the characteristic pivot masses \(M_p=1.69\times10^{10}\) and \(1.69\times10^{13}\,M_\odot\) for \BTKPten{} and \BTKPone{}, respectively [Eq.~\eqref{eq:pivot_mass}].}
    \label{fig:halo_bias}
\end{figure*}

Halo bias is a measure of the excess clustering of halos over that of dark matter. To obtain halo bias, we compute the halo--matter cross-spectrum \(P_{\rm hm}\) and the matter auto-spectrum \(P_{\rm mm}\) on a \(256^3\) mesh using nearest-grid-point assignment with its window correction and estimate the bias in each \(0.30\)-dex mass bin (requiring at least 200 halos and plotted at the bin median mass) as
\begin{equation}
    b_{\rm hm} = \frac{\sum_{\boldsymbol{k}} P_{\rm hm}(\boldsymbol{k})}
                       {\sum_{\boldsymbol{k}} P_{\rm mm}(\boldsymbol{k})},
    \label{eq:halo_matter_bias}
\end{equation}
where the sums run over independent Fourier modes in \(0.03\le k/(h\,{\rm Mpc}^{-1})\le0.10\) for the \(256\,h^{-1}{\rm Mpc}\) box and \(0.25\le k/(h\,{\rm Mpc}^{-1})\le0.60\) for the \(25\,h^{-1}{\rm Mpc}\) box. 

For individual bias uncertainties, we use an 8-octant spatial jackknife on the same overdensity grids: we mask out one octant at a time (so the missing-volume factor cancels in \(P_{\rm hm}/P_{\rm mm}\)) and take the standard jackknife variance across the eight subvolumes. For the \(b_{\rm BT}/b_{\rm PL}\) ratios, we compute the ratio within each jackknife subvolume before taking the variance; because the phase-matched runs share the same large-scale fluctuations (median correlation \(0.95\)), this reduces the ratio error bars by a median factor of \(0.24\) compared with treating the two models as independent.

In Figure~\ref{fig:halo_bias}, we use a spherical-overdensity (SO) \(M_{200m}\) catalog built from \textsc{HBT-HERONS} and \textsc{SOAP} \citep{Han2018HBTPlus,Victor25HBTHERONS}. Starting from \textsc{SOAP} centrals and resolved outer subhalos (\(N_{\rm bound}\ge80\) lying outside larger centrals' \(R_{200m}\)), we recompute \(M_{200m}\) around each subhalo center, discard the smaller halo whenever two \(R_{200m}\) spheres overlap (working from largest to smallest \(R_{200m}\)), and keep halos with at least 100 dark matter particles.

We evaluate the \citet{Tinker2010HaloBias} (hereafter T10) relation at \(\nu=\delta_{\rm c}/\sigma(M,z)\), with \(\delta_{\rm c}=1.686\), using the \(200\bar\rho_{\rm m}\) calibration. We compute \(\sigma(M,z)\) from each model's linear matter power spectrum with a spherical top-hat window whose comoving radius encloses mass \(M\) at the present mean matter density. 

Under the peak-background split, enhanced small-scale power increases \(\sigma(M,z)\) and lowers the peak height \(\nu\) at fixed halo mass, reducing halo rarity and lowering the bias most strongly in \BTKPone{} at high redshift. At \(z=8.52\), the median \BTKPone{}/PL bias ratio is \(0.55\) across the five common mass bins in the \(25\,h^{-1}{\rm Mpc}\) box. In the \(256\,h^{-1}{\rm Mpc}\) box over \(z=0\)--\(3.44\), where all selected bins lie well above the pivot mass (\(M_{200m}\ge5.0\times10^{11}\,M_\odot\gg M_p=1.69\times10^{10}\,M_\odot\)), \BTKPten{}/PL remains between \(0.99\) and \(1.02\) across all 23 paired bins. Below \(M_p\) in the \(25\,h^{-1}{\rm Mpc}\) box, \BTKPten{}/PL drops slightly below unity in the lowest-mass high-redshift bins, consistent with the T10 expectation. Specifically, it reaches \(0.95\pm0.01\) and \(0.97\pm0.01\) over \(M_{200m}\simeq5.0\times10^8\)--\(9.9\times10^8\,M_\odot\) at \(z=3.44\), and \(0.94\pm0.01\) and \(0.96\pm0.02\) over \(4.9\times10^8\)--\(9.7\times10^8\,M_\odot\) at \(z=8.52\).

At \(z=0\), the \(256\,h^{-1}{\rm Mpc}\) distinct halo bias measurements lie slightly below T10, with a median residual of \(-6.1\%\): individual bins span \(-14\%\) to \(+4\%\) over \(5\times10^{11}\lesssim M_{200m}/M_\odot\lesssim6\times10^{13}\) before rising to \(+12\%\)--\(13\%\) near \(2.5\times10^{14}\,M_\odot\). At higher redshift, the large-box measurements match T10 closely, with median residuals within \(0.4\%\) at \(z=1.07\) and \(1.8\%\) at \(z=3.44\). The few-percent \(z=0\) deficit reflects mild quasi-nonlinear scale dependence toward the upper end of our large-box \(k\) window (effective power-weighted wavenumber \(k_{\rm eff}\simeq0.07\,h\,{\rm Mpc}^{-1}\)), which slightly suppresses \(b_{\rm hm}(k)\) for low-\(\nu\) halos. In the \(25\,h^{-1}{\rm Mpc}\) box, the median residuals relative to T10 remain within \(10\%\) across all four redshifts (\(-4.8\%\) at \(z=0\), \(+8.7\%\) at \(z=1.07\), \(+9.3\%\) at \(z=3.44\), and \(-6.1\%\) at \(z=8.52\)), with larger single-bin offsets (up to \(+29\%\) near the high-mass end at \(z=1.07\)) reflecting mild nonlinear scale dependence and limited mode counts in the smaller volume.

\subsection{Half-Mass Redshift\label{subsub:HMR}}
The half-mass assembly redshift, \(z_{1/2}\), is the redshift at which a \(z=0\) halo first reaches half of its final FOF mass \(M_0\). For each \(z=0\) FOF halo, we follow its main progenitor branch (Sec.~\ref{subsec:halo_catalogs}) across 36 snapshots from \(z>19.4\) down to \(z=0\) and record its Warren-corrected FOF mass. For halos with \(M_0\ge 10^9\,M_\odot\), we measure \(z_{1/2}\) for approximately \(98\%\) of the sample in each simulation. We determine \(z_{1/2}\) by linear interpolation between the first pair of consecutive snapshots in which the recorded FOF mass increases through \(M_0/2\). We estimate the uncertainty on the mean assembly redshift from 4096 bootstrap resamples of the halos in each mass bin, separately for PL, \BTKPone{}, and \BTKPten{}.

\begin{figure}[tbp]
    \centering
    \includegraphics[width=\columnwidth]{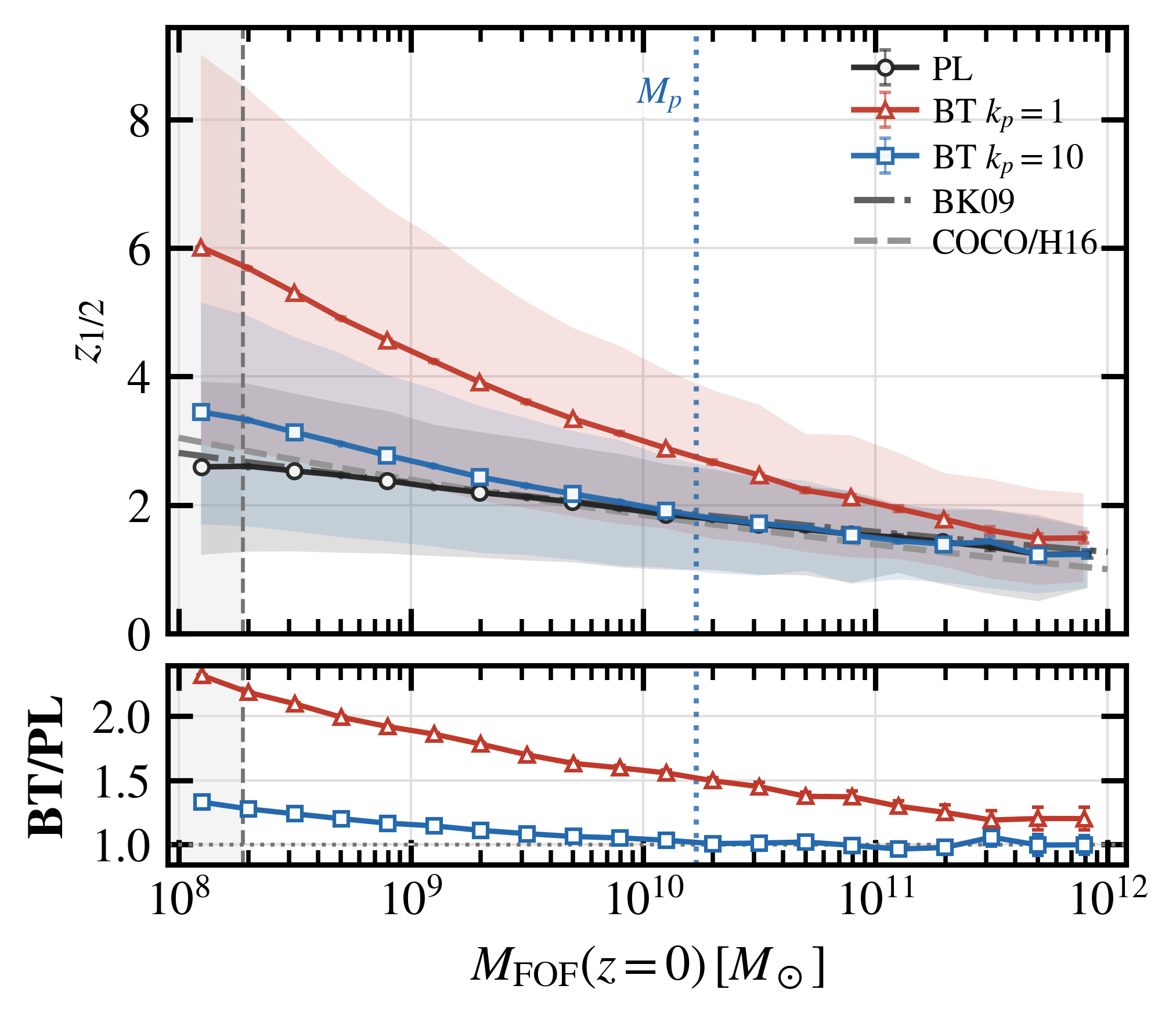}
    \caption{Half-mass assembly redshift \(z_{1/2}\) as a function of final FOF mass \(M_{\rm FOF}\) at \(z=0\) for the PL, \BTKPone{}, and \BTKPten{} simulations. The upper panel shows the mean \(z_{1/2}\) in each mass bin. Error bars give one halo-bootstrap standard error on the mean. The shaded bands span the 16th to 84th percentiles of the individual halo assembly redshifts. The dark-gray dot-dashed and gray dashed curves show the BK09 and COCO/Hellwing16 (labeled \texttt{COCO/H16} in the legend) external \(\Lambda\)CDM reference relations, respectively \citep{BoylanKolchin2009MSII,Hellwing16cocoproject}. The lower panel shows the ratio of the BT and PL mean \(z_{1/2}\) in each common mass bin, plotted at the geometric bin center, with 4096-resample bootstrap error bars. The gray vertical band marks the plotted low-mass region below the 100-particle scale \(1.9\times10^8\,M_\odot\). The blue vertical dotted line marks \(M_p=1.69\times10^{10}\,M_\odot\) for \BTKPten{} [Eq.~\eqref{eq:pivot_mass}], below which \BTKPten{} diverges upward from PL; \(M_p=1.69\times10^{13}\,M_\odot\) for \BTKPone{} lies above the plotted mass range.}
    \label{fig:half_mass_redshift}
\end{figure}

Figure~\ref{fig:half_mass_redshift} compares our measurements with the relations of \citet{BoylanKolchin2009MSII} (BK09) and \citet{Hellwing16cocoproject} (COCO/Hellwing16). BK09 measured the mean half-mass assembly redshift in the Millennium-II simulation using virial masses. COCO/Hellwing16 used the same fitting form with FOF masses. We evaluate both published relations at the mean final mass in each of our FOF mass bins. Note that the external simulations use different background cosmologies, and BK09 also uses a different halo-mass definition.

The PL measurements follow both external relations to within about \(0.1\) in \(z_{1/2}\) on average. Across the 15 resolved PL bins covering \(1.25\times10^9\le M_{\rm FOF}/M_\odot\le8.22\times10^{11}\), the mean absolute offset \(\langle|z_{1/2}^{\rm PL}-z_{1/2}^{\rm ref}|\rangle\) is \(0.05\) from BK09 and \(0.10\) from COCO/Hellwing16, with maximum offsets of \(0.13\) and \(0.21\), respectively.

At low final masses, halos in both blue-tilted models form earlier than PL halos, with the largest shift in \BTKPone{}. Around \(M_0\simeq1.25\times10^9\,M_\odot\), the mean \(z_{1/2}\) is \(2.28\) for PL, \(4.24\) for \BTKPone{}, and \(2.61\) for \BTKPten{}. The corresponding shifts relative to PL are \(\Delta z_{1/2}=1.96\) for \BTKPone{} and \(0.33\) for \BTKPten{}.

Around \(M_0\simeq7.9\times10^9\,M_\odot\), the mean \(z_{1/2}\) values are \(1.95\), \(3.12\), and \(2.05\) for PL, \BTKPone{}, and \BTKPten{}, giving BT--PL shifts of \(1.17\) and \(0.10\). At \(M_0\simeq2.0\times10^{11}\,M_\odot\), the values are \(1.43\), \(1.78\), and \(1.39\), respectively. The model with the largest high-redshift HMF enhancement therefore also has the largest assembly-time shift, especially below \(\sim10^{10}\,M_\odot\).

\subsection{Median Mass-Assembly Histories\label{subsub:MAH}}

\begin{figure}[tb]
    \centering
    \includegraphics[width=\columnwidth]{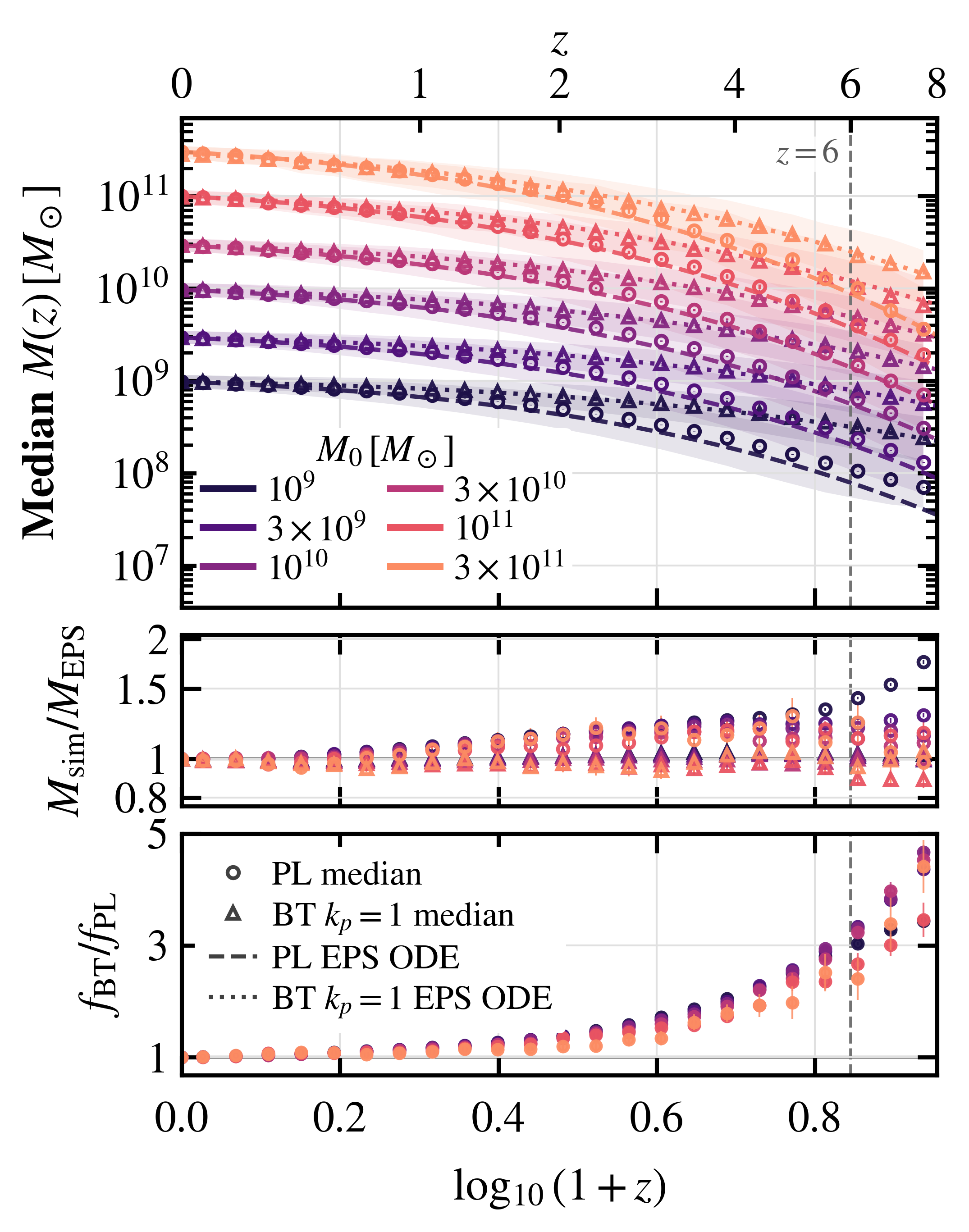}
    \caption{{\it Upper panel:} Median FOF mass-assembly histories for halos selected at \(z=0\) in six \(\pm0.1\)-dex windows around \(M_0=10^9\)--\(3\times10^{11}\,M_\odot\). Open circles show PL medians and open triangles show \BTKPone{} medians for detected \texttt{TrackId} main progenitors (bands show 16th--84th percentiles; error bars give \(1\sigma\) bootstrap errors from 4096 halo resamples; top axis marks redshift \(z\)). Dashed and dotted curves show EPS ODE integrations following \citet{Neistein2006} [Eq.~\eqref{eq:eps_mah_ode}, evaluated in our Planck 2018 cosmology with \(q=3.0\)] initialized at \(M_{\rm EPS}(0)=M_{0,{\rm med}}\). {\it Middle panel:} Simulation-to-EPS ratio \(M_{\rm sim}/M_{\rm EPS}\) at each snapshot. {\it Lower panel:} Filled circles show the normalized simulation ratio \(f_{\rm BT}/f_{\rm PL}\), where \(f(z)\equiv M_{\rm sim}(z)/M_{0,{\rm med}}\) interpolated in \(\log_{10}(1+z)\), with bootstrap uncertainties and shared symbol/line legend. Quantitative interpretation uses \(M_0\ge10^9\,M_\odot\) and \(z\le6\) (vertical dashed line).}
    \label{fig:mass_assembly_history_correa}
\end{figure}

Figure~\ref{fig:mass_assembly_history_correa} shows the median mass-assembly histories. We use \(M_0\) for the final FOF mass at the center of a selection window and \(M(z)\) for the corresponding main-progenitor FOF mass at redshift \(z\). We select halos at \(z=0\) in six Warren-corrected FOF mass windows with \(|\log_{10}[M_{\rm FOF}(z=0)/M_0]|\le0.1\). The windows are centered on \(M_0=10^9\), \(3\times10^9\), \(10^{10}\), \(3\times10^{10}\), \(10^{11}\), and \(3\times10^{11}\,M_\odot\). We follow the main progenitor branch of each selected halo using the \textsc{HBT-HERONS} merger trees (Sec.~\ref{subsec:halo_catalogs}). For visual clarity across the six mass windows, this comparison shows the two models, PL and \BTKPone{} (as shown in Sec.~\ref{subsub:HMR}, \BTKPten{} closely tracks PL above \(M_p=1.69\times10^{10}\,M_\odot\) and shows a much smaller assembly shift than \BTKPone{} at lower masses).

At each snapshot, only halos with an identified main progenitor contribute to the median \(M_{\rm FOF}(z)\). We do not interpolate across snapshots in which a progenitor is not identified. The number of contributing halos therefore decreases with redshift. We restrict the quantitative comparison to \(M_0\ge10^9\,M_\odot\) and \(z\le6\); for PL at \(M_0=10^9\,M_\odot\), the detected fraction is \(90.3\%\) at \(z=5.50\) and drops to \(83.6\%\) at \(z=6.15\) (and \(60.5\%\) at \(z=7.65\)), while for \BTKPone{} it remains \(>99\%\) at \(z\ge5.5\). As a result, the PL medians near \(M_0=10^9\,M_\odot\) and \(z\sim6\) are biased upward because the smallest progenitors drop below the 20-particle detection limit and are excluded.

We compare these histories with an extended Press--Schechter (EPS) mass-assembly model \citep{Bond1991ExcursionSet,LaceyCole1993MergerRates} obtained by directly integrating the ordinary differential equation (ODE) of \citet{Neistein2006}:

\begin{equation}
\label{eq:eps_mah_ode}
\frac{\mathrm{d}\ln M}{\mathrm{d}z}=-\sqrt{\frac{2}{\pi}}\,\delta_{\rm c}\left[S(M/q)-S(M)\right]^{-1/2}\left|\frac{\mathrm{d}D^{-1}}{\mathrm{d}z}\right|,
\end{equation}
where \(S(M)=\sigma^2(M)\) is the \(z=0\) linear density-contrast variance smoothed with a spherical top-hat filter enclosing mass \(M\) at the present mean matter density, \(\delta_{\rm c}=1.686\), and \(D(z)\) is the flat-\(\Lambda\)CDM linear growth factor normalized to \(D(0)=1\). While \citet{Neistein2006} calibrated \(q\simeq2.2\) for mean assembly histories, our simulations track median Warren-corrected FOF histories, so we use a single fixed mass-step parameter \(q=3.0\) across all six mass windows and both models. Using \(q=2.2\) instead increases \(|\mathrm{d}\ln M/\mathrm{d}z|\) by \(16\%\)--\(18\%\) and raises the \(z=6\) simulation-to-EPS offsets to \(+90\%\)--\(118\%\) (PL) and \(+28\%\)--\(46\%\) (\BTKPone{}), without changing the qualitative ordering.

To generate the EPS reference curves in Figure~\ref{fig:mass_assembly_history_correa}, we initialize Eq.~\eqref{eq:eps_mah_ode} at \(z=0\) with the measured median Warren-corrected final FOF mass of each sample, \(M_{\rm EPS}(0)=M_{0,{\rm med}}\), and integrate numerically from \(z=0\) to \(z=8\). The middle panel plots \(M_{\rm sim}(z_i)/M_{\rm EPS}(z_i)\) at each snapshot \(z_i\), and we evaluate the quoted offsets at \(z=1,2,4,\) and \(6\) via interpolation in \(\log_{10}(1+z)\). In the lower panel, each simulated median history is normalized to its own \(z=0\) sample median, \(f(z)\equiv M_{\rm sim}(z)/M_{0,{\rm med}}\), to form \(f_{\rm BT}(z)/f_{\rm PL}(z)\) at matched \(\log_{10}(1+z)\).

At fixed final FOF mass, both the simulations and the EPS ODE calculation predict larger progenitor masses for \BTKPone{} than for PL, with a gap that grows toward higher redshift and reflects earlier assembly in \BTKPone{}. This trend follows directly from Eq.~\eqref{eq:eps_mah_ode}: enhanced small-scale power in \BTKPone{} increases \(S(M/q)-S(M)\), lowering \(\lvert\mathrm{d}\ln M/\mathrm{d}z\rvert\) by more than a factor of two relative to PL and flattening the median mass-assembly curve. Quantitative agreement with the simulations at \(z=1,2,4,\) and \(6\) is much tighter for \BTKPone{} than for PL: across \(10^9\le M_0/M_\odot\le10^{11}\), the maximum absolute fractional offset \(\lvert M_{\rm sim}/M_{\rm EPS}-1\rvert\) is \(9\%\) for \BTKPone{} (and \(\le4\%\) over \(10^9\le M_0/M_\odot\le3\times10^{10}\)) compared with \(40\%\) for PL. At \(M_0=3\times10^{11}\,M_\odot\), the corresponding maxima drop to \(3\%\) and \(20\%\). Over the well-complete \(3\times10^9\le M_0/M_\odot\le10^{11}\) PL bins (where \(\ge97.6\%\) of progenitors remain detected at \(z=6\)), PL remains within \(24\%\) of the EPS ODE.

PL lies \(14\%\)--\(24\%\) above the spherical EPS ODE, while \BTKPone{} agrees within \(3\%\)--\(9\%\). Over \(z=2\)--\(6\) in the well-complete \(3\times10^9\le M_0/M_\odot\le10^{11}\) bins, the simulated PL logarithmic slope \(-\mathrm{d}\ln M/\mathrm{d}z\) closely parallels Eq.~\eqref{eq:eps_mah_ode}, agreeing within \(3\%\)--\(10\%\) over \(z=2\)--\(4\) and within \(3\%\) over \(z=4\)--\(6\). Almost the entire \(14\%\)--\(16\%\) offset accumulates at \(z<2\), where the simulated PL slopes are \(10\%\)--\(19\%\) shallower than the isolated spherical EPS rate, lifting \(M_{\rm sim}/M_{\rm EPS}\) between \(z=0\) and \(z=2\) when integrated backward from the matched \(z=0\) mass, before it plateaus to \(z=6\).

Two effects explain this slower low-redshift growth in PL simulations than the EPS ODE models. First, at \(z<2\), tidal fields in denser environments might suppress accretion in low-mass halos, pulling the median growth rate below the mean EPS rate.

Second, the \citet{Neistein2006} model is calibrated on \(M_{200c}\) merger trees rather than FOF main-progenitor histories. Checking the same \textsc{HBT-HERONS} trees in \(M_{200c}\) confirms that PL accretion at \(10^9\)--\(10^{10}\,M_\odot\) matches the EPS rate within \(5\%\) at \(z\ge2\) but drops to \(61\%\)--\(77\%\) (mean) at \(z\le0.6\) and \(50\%\)--\(69\%\) (median) at \(z\le1\), with negative 16th-percentile rates (indicating net mass loss in more than \(16\%\) of halos at low redshift).

At \(M_0=10^9\,M_\odot\), incomplete progenitor detection at \(z>4\) (dropping from \(97.9\%\) at \(z=4\) to \(85.2\%\) at \(z=6\)) adds an upward bias that raises the PL offset to \(40\%\). Because \BTKPone{} halos assemble earlier, their \(z<2\) fractional mass growth is less than half that of PL, reducing their sensitivity to late-time tidal suppression.

\subsection{Halo Internal Structure}

To test whether this earlier assembly also modifies internal halo structure, we measure spherically averaged radial density profiles and the concentration--mass relation.

\subsubsection{Radial Halo Density Profiles\label{subsub:DensityProfile}}

\begin{figure*}[tbp]
    \centering
    \includegraphics[width=\textwidth]{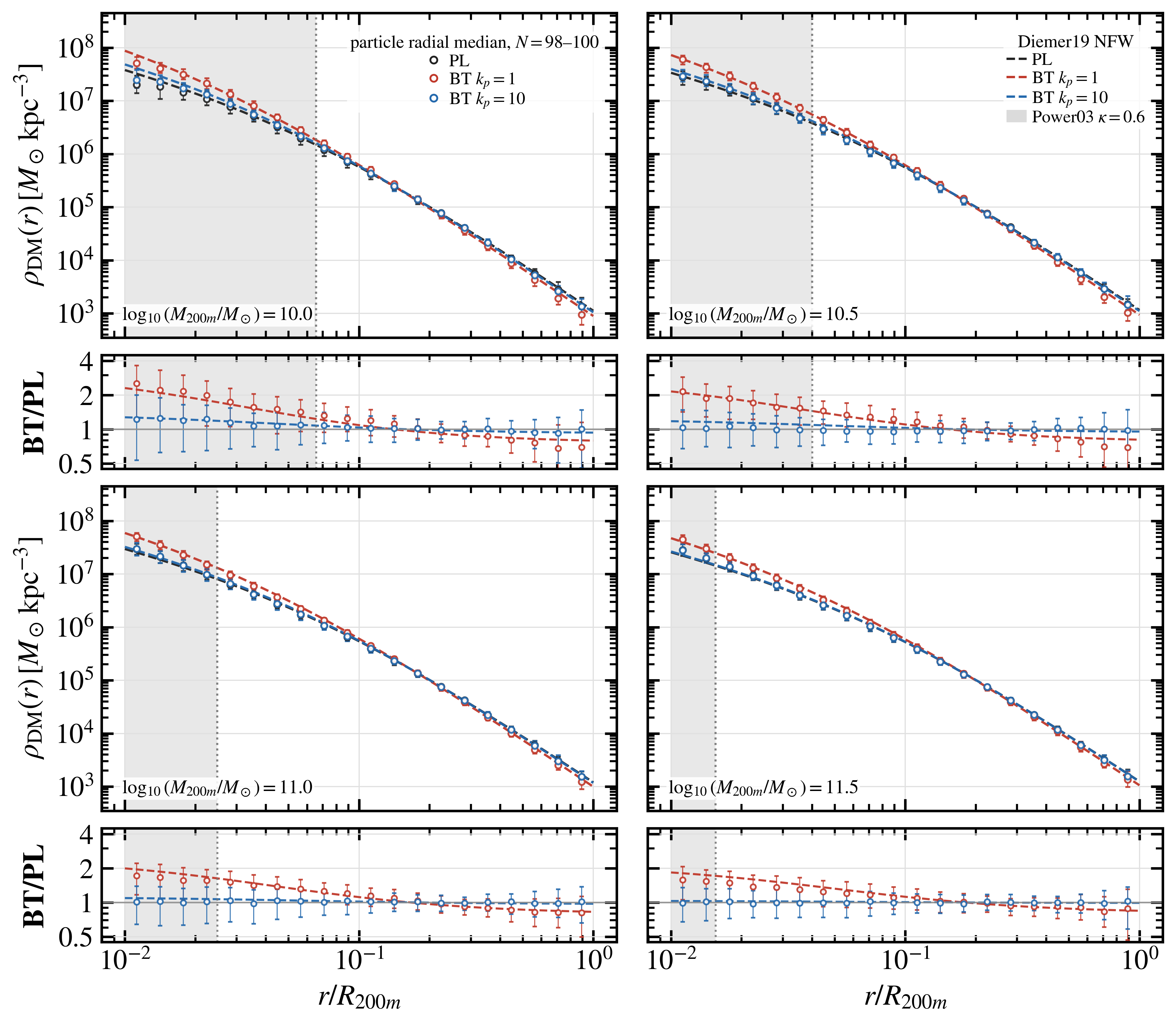}
    \caption{Spherically averaged dark matter density profiles at \(z=0\) for PL, \BTKPone{}, and \BTKPten{}, centered on the most-bound particle of each halo. The four panels have target masses \(\log_{10}(M_{200m}/M_\odot)=10.0,10.5,11.0,\) and \(11.5\). Open symbols show the median profiles for 100 halos per model and bin, except for \BTKPten{} in the highest mass bin, which has 98. Density error bars show the 16th--84th percentile halo-to-halo scatter across the selected halos. Lower panels show ratios of median profiles to PL, with error bars propagated from the upper-panel scatter. Dashed curves show the NFW predictions obtained using the D19 concentration--mass relation. The dotted line in each panel marks the largest of the three model medians of \(r_{\rm conv}/R_{200m}\), computed using Eq.~\eqref{eq:power_kappa} \citep{Power2003}. Gray shading marks smaller radii.}
    \label{fig:halo_density_analysis}
\end{figure*}

We stack the \(z=0\) profiles centered on the most-bound particle in four \(M_{200m}\) bins (Sec.~\ref{subsec:halo_catalogs}). Figure~\ref{fig:halo_density_analysis} compares median profiles measured directly from simulation particles with NFW profiles [Eq.~\eqref{eq:nfw_profile}] computed using the \citet{Diemer2019} (hereafter D19) concentration--mass relation for the corresponding PL and BT models. For each reference curve, we evaluate D19 at the bin's target mass \(M_{200m}\) to obtain \(c_{200m}\), then use that concentration in the NFW profile. 

To identify the radial convergence limit, we follow \citet{Power2003} and calculate
\begin{equation}
\kappa(r)=\frac{N(<r)}{8\ln N(<r)}
\left[\frac{200\bar\rho_{{\rm m},0}}{\overline{\rho}(<r)}\right]^{1/2},
\label{eq:power_kappa}
\end{equation}
where \(N(<r)\) is the enclosed dark matter particle count, \(\overline{\rho}(<r)\) is the mean enclosed density, and \(\bar\rho_{{\rm m},0}\) is the present-day cosmic mean matter density. We define \(r_{\rm conv}\) as the smallest radius at which \(\kappa\ge0.6\) \citep{Power2003}. At smaller radii, two-body relaxation can transfer energy to central particles and artificially flatten the measured density profile.

\BTKPone{} produces denser inner halo profiles than PL. At the innermost radius outside the shaded region in each mass bin, the \BTKPone{}/PL density ratio ranges from \(1.32\) to \(1.52\). The ratio decreases toward \(R_{200m}\), falling below unity (\(\sim0.7\)--\(0.8\)) in the outer halo because fixed \(M_{200m}\) requires mass conservation within \(R_{200m}\). The \BTKPten{}/PL ratio stays within \(0.93\)--\(1.08\) across all resolved radii because our stacked bins (\(M_{200m}\ge10^{10}\,M_\odot\)) lie near or above its pivot mass \(M_p=1.69\times10^{10}\,M_\odot\). This does not exclude stronger central-density enhancements in lower-mass halos below \(M_p\). Outside \(r_{\rm conv}\), the D19 NFW curves closely match all three simulated median profiles across all four mass bins and reproduce the BT/PL radial trends.

\subsubsection{Concentration--Mass Relation\label{subsub:concentration}}

We measure halo structure using \(c_{200c}\), defined in Sec.~\ref{subsec:halo_catalogs}. We keep halos with at least 100 dark matter particles, corresponding to \(M_{200c}\simeq1.9\times10^8\,M_\odot\) in the main runs, and require \(0<c_{200c}<500\). The concentration sample includes both relaxed and unrelaxed halos. 

\begin{figure*}[tbp]
    \centering
    \includegraphics[width=\textwidth]{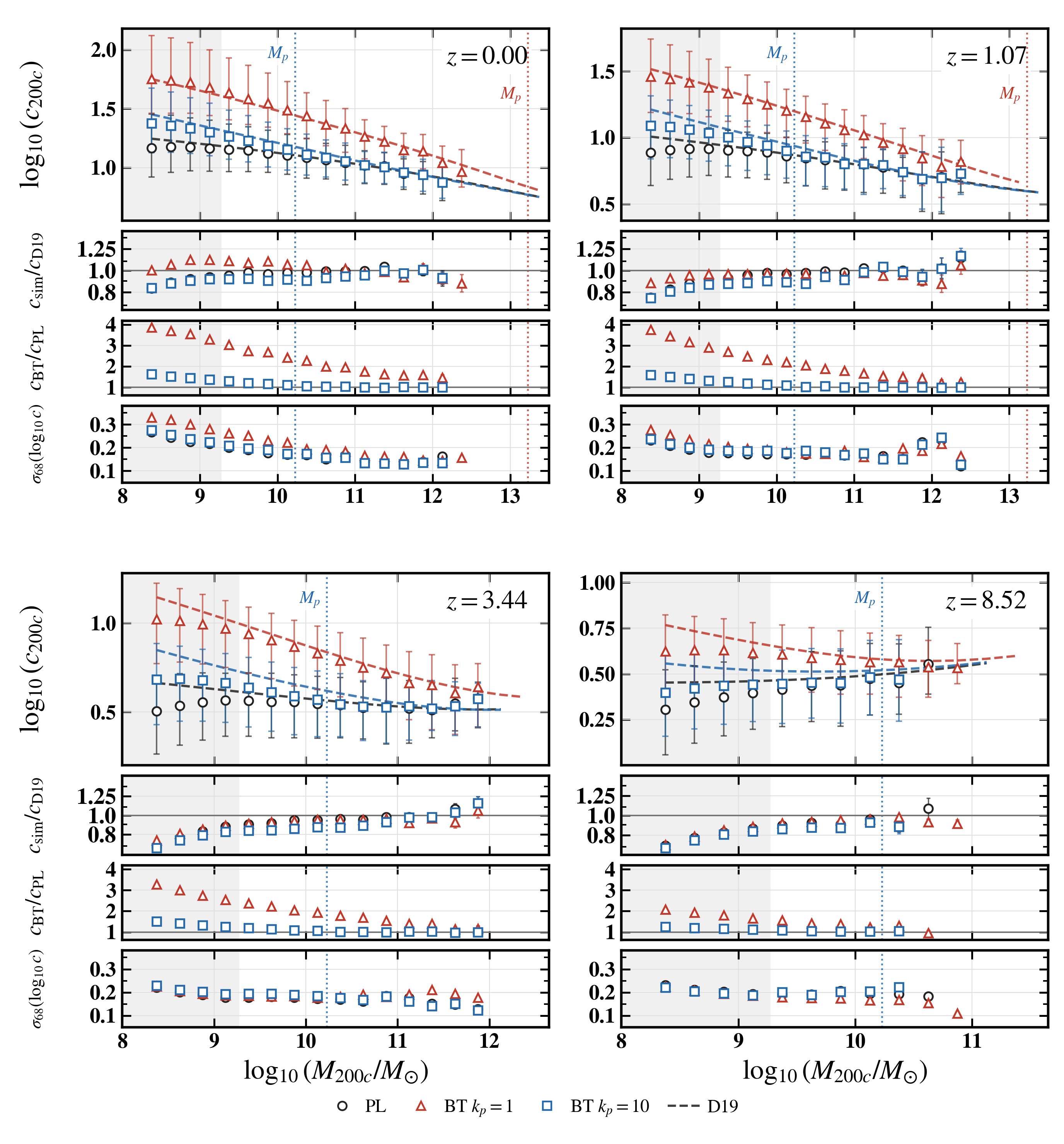}
    \caption{Concentration--mass relation for the full halo sample in PL, \BTKPone{}, and \BTKPten{}, compared with the D19 prediction for each input linear matter power spectrum. The upper rows show the median \(\log_{10}c_{200c}\) and its 16th--84th percentile halo-to-halo range. The second rows show \(c_{\rm sim}/c_{\rm D19}\) on a logarithmic scale. The third rows show the BT-to-PL median concentration ratio \(c_{\rm BT}/c_{\rm PL}\) in common mass bins. The bottom rows show the halo-to-halo concentration scatter \(\sigma_{68}(\log_{10}c)=0.5(P_{84}-P_{16})\). Error bars in the second and third rows denote standard errors on the sample median, \(\sigma_{\rm med}\simeq 1.253\,\sigma_{68}(\log_{10}c)/\sqrt{N}\), propagated into \(c_{\rm BT}/c_{\rm PL}\). Plotted bins contain at least 20 halos with \(N_{\rm DM}\ge100\) (required in both samples for ratios). Gray shading marks masses below the 1000-particle scale. Vertical dotted blue and red lines mark the characteristic pivot masses \(M_p=1.69\times10^{10}\) and \(1.69\times10^{13}\,M_\odot\) for \BTKPten{} and \BTKPone{} [Eq.~\eqref{eq:pivot_mass}] whenever they fall within the plotted mass range of a panel.}
    \label{fig:concentration_comparison_d19}
\end{figure*}

The simulation points in Figure~\ref{fig:concentration_comparison_d19} show the median \(\log_{10}c_{200c}\) in 0.25-dex mass bins over \(8.0 \le \log_{10}(M_{200c}/M_{\odot}) \le 13.5\), with error bars given by the 16th--84th percentile scatter. The curves show the D19 concentration--mass relation. We evaluate each concentration--mass relation in \textsc{Colossus}~1.3.16 \citep{Diemer2018}, using the \(200c\) mass definition and the input linear matter power spectrum of the corresponding simulation. We compute the linear variance with a spherical top-hat filter and use the published parameters for each model. Recall from Sec.~\ref{subsec:halo_catalogs} that \textsc{SOAP} derives \(c_{200c}\) from the first radial moment rather than from profile fitting outside \(r_{\rm conv}\).

Both blue-tilted models produce higher concentrations than PL at low halo mass, with a much stronger boost in \BTKPone{}. At \(z=0\), over the lowest mass interval entirely above the 1000-particle cut (\(10^{9.5}\le M_{200c}/M_\odot\le10^{10}\), where \(r_s>\epsilon_{\rm Pl}\) in \BTKPone{}), the median \(c_{200c}\) exceeds PL by factors of \(2.71\) for \BTKPone{} and \(1.19\) for \BTKPten{}. These factors remain \(2.27\) and \(1.06\) over \(10^{10.25}\)--\(10^{10.5}\,M_\odot\), well above the force-softening scale (\(r_s>2.8\,\epsilon_{\rm Pl}\)). Direct NFW fits to the \(r\ge r_{\rm conv}\) profiles in Figure~\ref{fig:halo_density_analysis} independently give \(c_{200c}^{\rm BT1}/c_{200c}^{\rm PL}=2.75\) at \(M_{200m}=10^{10}\,M_\odot\), confirming that force softening does not inflate the \textsc{SOAP} concentration boost.

The stronger concentration enhancement in \BTKPone{} follows the same ordering as the HMF and assembly-history changes. Its lower pivot enhances a broader range of resolved modes than in \BTKPten{}. Halo concentration is linked to formation history and responds to changes in the linear matter spectrum \citep{Ludlow2016WDMConcentration,Brown2020HaloPPS}.

In general, the D19 relation agrees well with the simulation data within \(\sim 10\%\). We evaluate the models across the 115 bins lying entirely above the 1000-particle scale (\(M_{200c}=1.89\times10^9\,M_\odot\)) with at least 20 halos per bin. Across all 115 bins, the median absolute fractional residual \(\lvert c_{\rm sim}/c_{\rm theory}-1\rvert\) is \(5.0\%\) for D19, \(6.0\%\) for the \citet{Ishiyama2021} (hereafter I21) all-halo fit, and \(11.2\%\) for \citet{Ludlow2016WDMConcentration} (hereafter L16; dropping to \(4.9\%\) on the L16-relaxed sample in Appendix~\ref{app:concentration_alternative_models}). D19 tracks PL (median signed residual \(-2.1\%\)) and \BTKPone{} (\(-4.0\%\)) closely, but overpredicts \BTKPten{} (\(-7.3\%\)) because D19 depends on the local power-spectrum slope \(n_{\rm eff}(k)\), where the sharp break at \(k_p=10\,h\,{\rm Mpc}^{-1}\) produces an abrupt upward step. In contrast, the I21 all-halo fit matches PL (\(+0.3\%\)) and \BTKPten{} (\(+3.9\%\)) closely, yet underpredicts \BTKPone{} (\(+12.2\%\)). The maximum D19 deviation in any single bin is \(16.3\%\). A companion study \citep{Wu26Lensing} found the D19 relation also agrees well with simulation results covering \(M_{\rm halo}\sim10^7\)--\(10^{10}\,M_\odot\), extending the mass range considered here.

At \(z=0\), the concentration scatter \(\sigma_{68}(\log_{10}c)=0.5(P_{84}-P_{16})\) increases toward lower halo mass. Over \(10^{9.5}\le M_{200c}/M_\odot<10^{10}\), the median \(\sigma_{68}(\log_{10}c)\) is \(0.18\), \(0.24\), and \(0.19\) for PL, \BTKPone{}, and \BTKPten{}, respectively. Over \(10^{10.5}\le M_{200c}/M_\odot<10^{11.5}\), the corresponding values are \(0.15\), \(0.18\), and \(0.15\). \citet{Maccio2007ConcentrationScatter} studied \(z=0\) halos with virial masses over \(3\times10^9\lesssim M_{\rm vir}/(h^{-1}M_\odot)\lesssim3\times10^{13}\). They reported a total scatter of \(\sigma_{\ln c}=0.40\pm0.03\) and an intrinsic scatter of \(0.33\pm0.03\), corresponding to \(\sigma_{\log_{10}c}=0.174\pm0.013\) and \(0.143\pm0.013\), respectively. Their total scatter is close to our low-mass PL value, while their intrinsic scatter is close to our high-mass PL value. This comparison is approximate because the two studies use different halo-mass definitions and scatter estimators.

In Appendix~\ref{app:concentration_alternative_models}, we also evaluate the I21 and L16 models and show reasonable agreement with the simulations. For the full halo sample, L16 gives the smallest median difference at \(z=0\) (\(3.5\%\)), and D19 gives the smallest at \(z=1.07\) (\(3.9\%\)). The I21 all-halo fit gives the smallest median difference at \(z=3.44\) (\(4.8\%\)) and \(z=8.52\) (\(2.9\%\)).

\subsection{Power Spectrum\label{subsub:PS}}

We measure the nonlinear matter power spectrum from the full dark matter density field. For each snapshot, we assign particle masses onto a \(1024^3\) mesh using fourth-order piecewise cubic spline (PCS) interpolation with two-grid Fourier interlacing and \(\mathrm{sinc}^{-4}\) window deconvolution. We then compute the isotropically averaged spectrum and subtract the Poisson shot-noise term \(P_{\rm shot}=L_{\rm box}^3/N_{\rm p}\), where \(N_{\rm p}\) is the total number of particles. We use the phase-pair-averaged spectra \citep{Pontzen2016Inverted} (see Sec.~\ref{sec:IC} for details) for the \(25\,h^{-1}{\rm Mpc}\) runs and form the BT/PL ratios from these spectra.

\begin{figure*}[tbp]
    \centering
    \includegraphics[width=\textwidth]{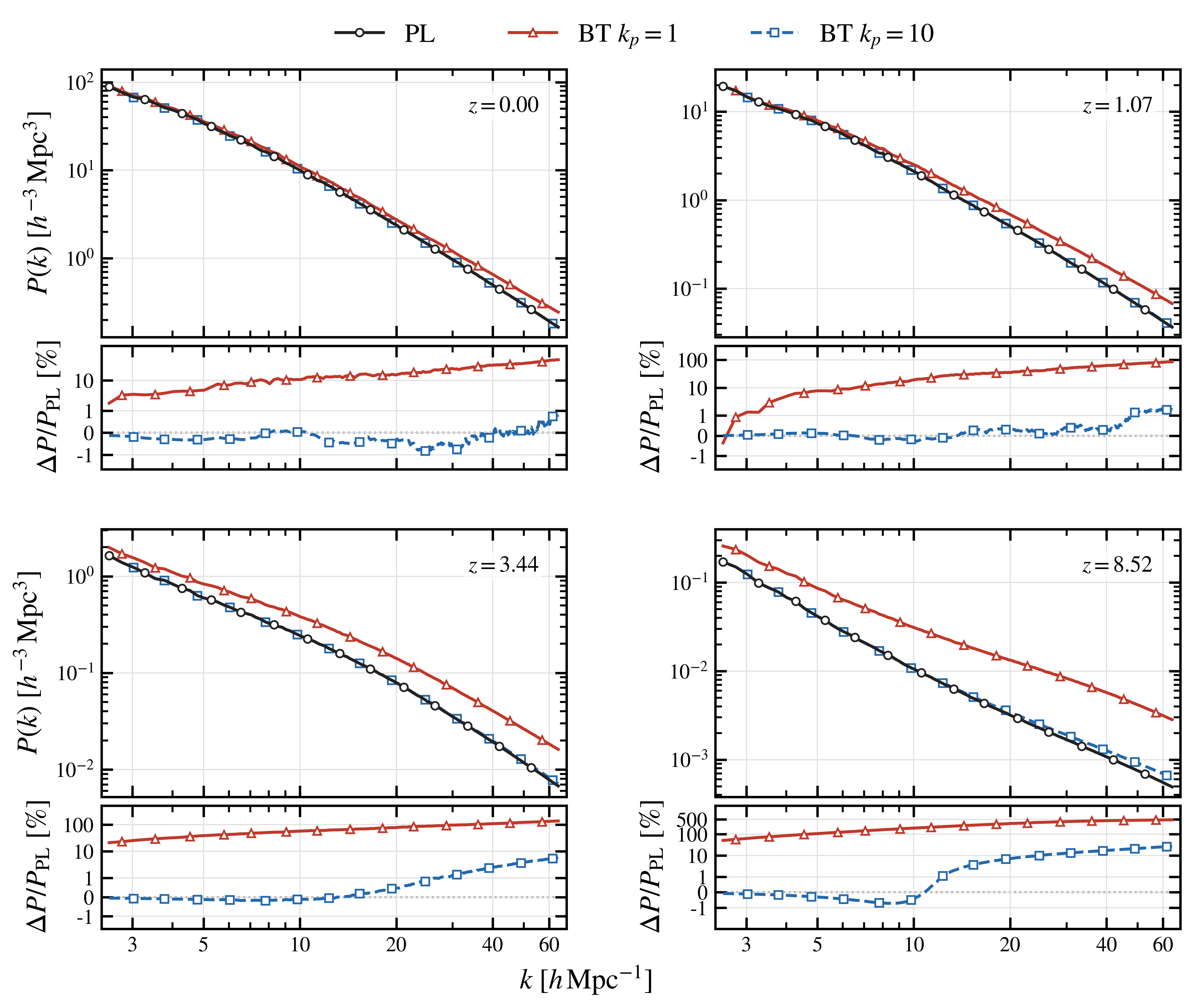}
    \caption{Nonlinear matter power spectra and fractional differences relative to PL in the \(25\,h^{-1}{\rm Mpc}\), \(1024^3\) simulations at \(z=0\), \(1.07\), \(3.44\), and \(8.52\). Upper panels show the phase-pair-averaged PL, \BTKPone{}, and \BTKPten{} spectra, measured with a \(1024^3\) interlaced PCS estimator with \(\mathrm{sinc}^{-4}\) window deconvolution. Lower panels show \(\Delta P/P_{\rm PL}=(P_{\rm BT}-P_{\rm PL})/P_{\rm PL}\) in percent on symmetric logarithmic axes, with a linear interval from \(-1\%\) to \(1\%\). Horizontal dotted lines mark zero. Both BT models use \(m_s=1.5\), with \(k_p=1\) and \(10\,h\,{\rm Mpc}^{-1}\), respectively. The panels share a common \(k\) axis over \(10k_{\rm f}\le k\le0.50k_{\rm Ny}\).}
    \label{fig:power_spectra_ratio_z0}
\end{figure*}

Figure~\ref{fig:power_spectra_ratio_z0} compares PL, \BTKPone{}, and \BTKPten{} at four redshifts. The displayed interval is \(10k_{\rm f}\le k\le0.50k_{\rm Ny}\), or \(2.51\lesssim k/(h\,{\rm Mpc}^{-1})\lesssim64.3\), where \(k_{\rm f}=2\pi/L_{\rm box}\) and \(k_{\rm Ny}=\pi N_{\rm mesh}/L_{\rm box}\), with \(N_{\rm mesh}=1024\) (matching the \(0.5\,k_{\rm Ny}\) particle-grid boundary in Figure~\ref{fig:power_spectrum_comparison}). The BT and PL spectra in each ratio are measured within the same box. The finite box excludes long-wavelength modes and massive \(M\gtrsim10^{13}\,M_\odot\) halos dominating the one-halo term at \(z=0\), which can shift the absolute power and relative low-redshift enhancement \citep{Takahashi2008FiniteModes}. Appendix~\ref{app:trusted_ranges} [Eq.~\eqref{eq:finite_mode_power_error}] summarizes the sampling error due to finite modes. A direct check against our \(256\,h^{-1}{\rm Mpc}\) runs confirms this limitation of finite-box sizes at \(z=0\) and \(k=5\,h\,{\rm Mpc}^{-1}\), with \(P_{\rm PL}(25)/P_{\rm PL}(256)=0.62\) and the \BTKPone{} enhancement increasing from \(+1.8\%\) in the \(256\,h^{-1}{\rm Mpc}\) box to \(+4.8\%\) in the phase-paired \(25\,h^{-1}{\rm Mpc}\) runs. At \(z=3.44\) the two boxes agree much more closely (ratio \(P_{\rm PL}(25)/P_{\rm PL}(256)=0.87\)). Extending to a higher-resolution \(5\,h^{-1}{\rm Mpc}\) \BTKPone{} run gives \(P(25)/P(5)=0.90\) at \(z=8.52\) and \(1.09\) at \(z=0\) near \(k\simeq64\,h\,{\rm Mpc}^{-1}\).

\BTKPone{} has more small-scale power than PL, with a larger enhancement at higher redshift and higher \(k\). At \(z=0\), the power exceeds PL by approximately \(5\%\), \(11\%\), and \(16\%\) near \(k=5\), \(10\), and \(20\,h\,{\rm Mpc}^{-1}\), respectively, rising further to \(48\%\) near \(k\simeq64.1\,h\,{\rm Mpc}^{-1}\) (\(0.50\,k_{\rm Ny}\)). At \(z=8.52\) and \(k\simeq20\,h\,{\rm Mpc}^{-1}\), the enhancement is approximately \(321\%\) (lower panels of Figure~\ref{fig:power_spectra_ratio_z0}). In contrast, \BTKPten{} stays within \(1\%\) of PL at \(z=0\) and within \(1.8\%\) at \(z=1.07\). Above \(k_p=10\,h\,{\rm Mpc}^{-1}\), the \BTKPten{} power excess rises to \(5.7\%\) at \(z=3.44\) and \(27\%\) at \(z=8.52\) near \(k\simeq64.1\,h\,{\rm Mpc}^{-1}\). Relative to the input spectra at \(z_i=200\), nonlinear mode coupling erases most of the small-scale boost by \(z=0\): in \BTKPone{}, the initial enhancements of \(+397\%\) at \(k=20\,h\,{\rm Mpc}^{-1}\) and \(+826\%\) at \(k=64.1\,h\,{\rm Mpc}^{-1}\) drop to \(+16\%\) and \(+48\%\) at \(z=0\), respectively, while in \BTKPten{} the initial enhancements of \(+45\%\) and \(+170\%\) at the same wavenumbers drop to within \(1\%\) of PL (\(-0.3\%\) and \(+0.8\%\)) at \(z=0\).

\section{Discussion and Limitations}
\label{sec:discussion}

\subsection{Physical Interpretation of the Main Trends}

Enhancing the primordial power spectrum above \(k_p\) increases \(\sigma(M,z)\) on scales \(M \lesssim M_p\) [Eq.~\eqref{eq:pivot_mass}] and lowers the peak height \(\nu(M,z)\equiv\delta_{\rm c}/\sigma(M,z)\) at fixed mass, making halos less rare and shifting collapse earlier. Because fixed-mass halos lie farther on the steep high-\(\nu\) exponential tail at higher redshift, the HMF enhancement is strongest at high \(z\) below \(M_p\) and weakens toward \(z=0\), while assembly-history and central-density differences persist. Across our figures, \(M_p\) marks this common transition scale: \BTKPten{} tracks PL above \(M_p=1.69\times10^{10}\,M_\odot\) and departs below it, while \BTKPone{} lies below \(M_p=1.69\times10^{13}\,M_\odot\) over most of our mass range and converges toward PL only near \(M_p\).

Because \BTKPten{} restricts the added power to smaller scales, its departures from PL fade more rapidly with mass than in \BTKPone{}. Under the peak-background split, the same reduction in \(\nu(M,z)\) lowers halo bias most strongly in \BTKPone{} at high redshift, while nonlinear growth and mergers further reduce the abundance contrast toward \(z=0\).

\subsection{Relation to Previous Work}

Analytic and semi-analytic studies have examined halo abundances and structure for enhanced small-scale power. \citet{Parashari23JWSTPPS} used the Sheth--Tormen halo mass function to estimate high-redshift stellar mass densities. \citet{Brown2020HaloPPS} and \citet{Inman23EnhancedSmallScaledarkage} studied enhanced early collapse and nonlinear power across tilted or small-scale-boosted cosmologies. On smaller scales, \citet{Esteban2024lumpyDM} modeled how enhanced small-scale power changes dwarf-halo concentrations and satellite kinematics, and \citet{Dekker25DwarfPPS} combined a concentration model with existing \(\Lambda\)CDM merger trees and a galaxy-formation model. While those studies predict boosted high-redshift abundances and dwarf concentrations from \(\sigma(M)\), our \(N\)-body suite tests published analytic models directly without refitting. For example, Reed07 matches \(f_{\rm BT}/f_{\rm PL}\) to \(2\%\)--\(3\%\) at \(z\le3.44\) but overpredicts \BTKPone{}/PL by \(18\%\)--\(47\%\) at \(z\ge8.52\), and D19 typically reproduces resolved \(c_{200c}\) medians within \(\sim10\%\) (maximum \(16.3\%\)).

Other studies ran cosmological simulations with modified power spectra. \citet{Hirano15BlueTiltedPPS,Hira24bluetilt} studied halo abundance, minihalo collapse, and high-redshift galaxies for blue-tilted spectra at \(z\gtrsim10\), and \citet{Tkac24BumpyPPS} measured halo mass functions for spectra with a Gaussian bump. These studies focused mainly on halo abundance at high redshift; here, following a single phase-matched periodic-box suite down to \(z=0\) links that early excess continuously to halo bias, median assembly histories, radial density profiles, concentrations, and nonlinear matter power.

\citet{Wu25BT} and \citet{Nadler2025enhanced} used zoom-in simulations of Milky Way--mass halos to study their subhalos and boosted central concentrations. Our periodic-box simulations complement those zoom-in suites by measuring ensemble halo statistics, bias, and matter power across the full simulation volume over four decades in halo mass.

\subsection{Connection to Observations}

While blue-tilted spectra enhance high-redshift halo abundances and could increase the number of faint galaxies accessible to the James Webb Space Telescope (JWST), \BTKPten{} alone is insufficient to boost the abundance of bright high-redshift galaxies. Bright JWST galaxies typically reside in \(M_h\gtrsim10^{10}\)--\(10^{11}\,M_\odot\) halos, near or above the \BTKPten{} pivot mass (\(M_p=1.69\times10^{10}\,M_\odot\)), where \BTKPten{} closely matches PL and only enhances lower-mass halos (\(M_h\lesssim4\times10^9\,M_\odot\)). Producing a substantial excess of bright high-redshift hosts therefore requires a lower pivot wavenumber (as in \BTKPone{}) or an additional power enhancement below \(k\sim10\,h\,{\rm Mpc}^{-1}\), alongside a galaxy-formation model for quantitative predictions.

Dwarf-galaxy dynamics and strong-lensing perturbers provide complementary tests. The observed central density of nearby dwarf galaxies is a useful probe of the small-scale power spectrum, since enhanced small-scale power can boost halo concentrations \citep{Dekker25DwarfPPS,Esteban2024lumpyDM}. Strong gravitational lensing of quadruply imaged quasars can also constrain the small-scale primordial power spectrum, since enhanced power can increase the abundance and concentrations of low-mass dark matter halos \citep{Gilman22SubgalacticPPS}.

In particular, strong-lensing analyses have identified unusually dense low-mass perturbers in SDSS J0946+1006 and JVAS B1938+666 \citep{Minor2021HighConcentration,Tajalli2025DensePerturbers}, often requiring \(3\)--\(5\times\) concentration or inner-density enhancements relative to standard \(\Lambda\)CDM. Since blue-tilted models can enhance halo concentrations, we explore their potential to explain the over-dense strong-lensing perturbers in a companion paper \citep{Wu26Lensing}.

Finally, cosmic-dawn 21-cm signals are sensitive primarily to minihalos (\(M_h\sim10^5\)--\(10^8\,M_\odot\)) below our \(10^8\,M_\odot\) FOF threshold, so our simulations directly resolve the atomic-cooling halo regime and provide a basis for extrapolating to lower masses \citep{Munoz20SmallScale21cm,deKruijf25DarkAges,Zhu26SKAPPS}. A companion study extends these simulations to cosmic-dawn 21-cm modeling \citep{Yang26SKA21cm}.

\subsection{Numerical and Modeling Limitations}

The main limitations are the dark-matter-only setup, limited sampling of initial random phases, finite mass resolution, finite force resolution, and finite box size.

First, the simulations are collisionless dark-matter-only runs. This setup isolates the gravitational effect of the modified primordial power-spectrum model, but it omits gas cooling, star formation, stellar and active galactic nucleus feedback, and reionization. These processes can change halo density profiles, subhalo survival, and the connection between halos and galaxies.

Second, the main halo comparisons use a single initial realization per model. Phase matching suppresses sample variance in PL--BT ratios, but does not measure scatter across independent realizations. All plotted halo uncertainties measure internal statistical variance only: Poisson counting intervals for the HMF, 8-octant spatial jackknife errors for halo bias (paired across models for BT/PL), and halo-bootstrap errors for assembly histories. Radial profiles and upper-panel concentrations show 16th--84th percentile halo-to-halo scatter, with propagated errors on profile ratios and median standard errors on concentration ratios. These error bars do not include cosmic variance across independent volumes.

Third, finite particle resolution, radial convergence, and box size restrict our quantitative comparisons to the mass, redshift, radial, and wavenumber ranges summarized in Table~\ref{tab:trusted_ranges}. Appendix~\ref{app:fof_hmf_resolution} separately tests the effects of mass resolution and box volume on the FOF mass function.

\section{Conclusions}
\label{sec:conclusion}

We used dark-matter-only cosmological \(N\)-body simulations to study how enhanced small-scale primordial power affects nonlinear structure formation, comparing a standard power-law (PL) model with two blue-tilted (BT) models (\BTKPone{} and \BTKPten{}, \(m_s=1.5\); Eq.~\eqref{eq:bt_input_power}).

The main conclusions are as follows:
\begin{enumerate}
    \item Enhanced small-scale primordial power increases halo abundance most strongly at low mass and high redshift (Sec.~\ref{subsub:HMF}). At a friends-of-friends halo mass \(M_{\rm FOF}\simeq1.21\times10^9\,M_\odot\), the \BTKPone{}/PL ratio decreases from \(4.81\) at \(z=8.52\) to \(1.42\) at \(z=0\), while \BTKPten{} produces a smaller change. The \(M_{200c}\) spherical-overdensity mass function shows the same trend (Figure~\ref{fig:m200c_bocquet16_hmf}).

    The median residuals relative to the Reed07 \citep{Reed_2007} and B16 \citep{Bocquet2016} mass functions remain below \(8\%\) at \(z=0\) and \(3.44\) and reach \(32\%\) at \(z=8.52\), before diverging in the extrapolated \(z=10.52\)--\(19.41\) range (\(+7\%\) to \(+107\%\) above Reed07 across models, and down to \(-67\%\) below B16 in PL).

    \item Enhanced small-scale primordial power lowers the halo bias of fixed-mass halos, especially at low halo mass and high redshift (Sec.~\ref{subsec:halo_bias}). For distinct \(M_{200m}\) halos at \(z=8.52\) in the \(25\,h^{-1}{\rm Mpc}\) box, the median \BTKPone{}/PL bias ratio across the five common mass bins is \(0.55\). In \BTKPten{}, the ratio remains \(0.99\)--\(1.02\) above \(M_p\) across all 23 paired bins in the \(256\,h^{-1}{\rm Mpc}\) box at \(z=0\)--\(3.44\) (\(M_{200m}\ge5.0\times10^{11}\,M_\odot\)). Below \(M_p\), it drops to \(0.94\)--\(0.97\) over \(M_{200m}\simeq5\times10^8\)--\(10^9\,M_\odot\) at \(z=3.44\)--\(8.52\) in the \(25\,h^{-1}{\rm Mpc}\) box. The T10 model \citep{Tinker2010HaloBias} provides a reasonably good fit to the BT halo bias, with median residuals within \(10\%\) across both simulation boxes.

    \item Enhanced small-scale primordial power shifts halo assembly earlier (Sec.~\ref{subsub:HMR}). For halos with a present-day halo mass \(M_0\simeq1.25\times10^9\,M_\odot\), the half-mass assembly redshift \(z_{1/2}\) increases from \(2.28\) in PL to \(4.24\) in \BTKPone{} and \(2.61\) in \BTKPten{}. The full mass-assembly histories also show earlier assembly in \BTKPone{} than in PL (Sec.~\ref{subsub:MAH}).

    Across \(10^9\le M_0/M_\odot\le10^{11}\), integrating the \citet{Neistein2006} EPS ODE with \(q=3.0\) matches the median histories at \(z=1\)--\(6\) within \(40\%\) for PL (\(24\%\) above \(3\times10^9\,M_\odot\)) and \(9\%\) for \BTKPone{} (\(\le4\%\) below \(3\times10^{10}\,M_\odot\)). At \(M_0=3\times10^{11}\,M_\odot\), the offsets shrink to \(20\%\) and \(3\%\). Reverting to the mean-history value \(q=2.2\) raises the \(z=6\) offsets to \(+90\%\)--\(118\%\) for PL and \(+28\%\)--\(46\%\) for \BTKPone{}.

    \item Enhanced small-scale primordial power increases low-mass halo concentrations and steepens inner density profiles below \(M_p\) (Secs.~\ref{subsub:DensityProfile} and \ref{subsub:concentration}). In our stacked \(M_{200m}\ge10^{10}\,M_\odot\) bins, \BTKPone{} produces denser inner profiles than PL, while \BTKPten{} (whose \(M_p\) lies near the lowest bin) stays within \(0.93\)--\(1.08\) of PL outside the convergence radius. At \(z=0\), the median \(c_{200c}\) over \(10^{9.5}\)--\(10^{10}\,M_\odot\) (the lowest resolved interval above 1000 particles, where \(r_s>\epsilon_{\rm Pl}\)) exceeds PL by factors of \(2.71\) for \BTKPone{} and \(1.19\) for \BTKPten{}.

    For the \(0.25\)-dex mass bins lying entirely above \(M_{200c}=1.89\times10^9\,M_\odot\) and containing at least 20 halos, the D19 concentration--mass relation typically agrees with the simulation medians within \(\sim10\%\) (median difference \(5\%\), maximum \(16.3\%\)) for PL, \BTKPone{}, and \BTKPten{} at all four redshifts (Sec.~\ref{subsub:concentration}) \citep{Diemer2019}.

    \item \BTKPone{} boosts the nonlinear matter power spectrum at high \(k\), most strongly at high redshift: enhancements over PL reach \(16\%\) (\(z=0\)) and \(321\%\) (\(z=8.52\)) at \(k\simeq20\,h\,{\rm Mpc}^{-1}\), rising to \(48\%\) at \(z=0\) near \(k\simeq64.1\,h\,{\rm Mpc}^{-1}\) (\(0.50\,k_{\rm Ny}\)). Across \(2.51\le k/(h\,{\rm Mpc}^{-1})\le64.3\), \BTKPten{} stays within \(1.8\%\) of PL at \(z\le1.07\) and rises above \(k_p=10\,h\,{\rm Mpc}^{-1}\) to \(5.7\%\) at \(z=3.44\) and \(27\%\) at \(z=8.52\). Nonlinear mode coupling erases most of the initial small-scale boost by \(z=0\) (Sec.~\ref{subsub:PS}; Figure~\ref{fig:power_spectra_ratio_z0}).
\end{enumerate}

Future work should test other enhanced primordial spectra, including localized Gaussian bumps \citep{Tkac24BumpyPPS} and smooth blue tilts \citep{2026arXiv260522161K}, against the same analytic models. Simulations with independent random phases and different box sizes are needed to measure variation among realizations and finite-volume effects. Connecting these models to observations will also require semi-analytic or hydrodynamic galaxy-formation models. Dwarf galaxies, strong-lensing systems \citep{Wu26Lensing}, high-redshift galaxy counts, and 21-cm observations \citep{Yang26SKA21cm} can probe the primordial power spectrum on subgalactic scales.

\section*{Data Availability}

The reduced measurements, compact halo catalogs, and figure reproduction materials are available in the Zenodo v1.2.0 release\footnote{\url{https://doi.org/10.5281/zenodo.24455135}}. The accompanying GitHub repository\footnote{\url{https://github.com/HainaHuang729/nonlinear-evolution-of-cosmological-structures-with-enhanced-primordial-power-spectrum}} contains the manuscript source, analysis scripts, and reduced measurements, including the halo-bias tables, radial density profiles, assembly histories, and nonlinear power spectra. The particle snapshots and full \textsc{HBT-HERONS}/\textsc{SOAP} catalogs are excluded because of their size.

\begin{acknowledgments}

The research in this paper used version 1.0.0 of the \textsc{SWIFT} open-source simulation code \citep{Schaller2024SWIFT}, \textsc{Music2-MonofonIC} \citep{Hahn2020MUSIC2monofonIC,Michaux2021MUSIC2monofonIC}, \textsc{HBT-HERONS} \citep{Victor25HBTHERONS}, \textsc{SOAP} \citep{McGibbon2025SOAP}, and \textsc{Colossus} \citep{Diemer2018}. This work also used Matplotlib \citep{Hunt07matplotlib}, NumPy \citep{vand11numpy}, SciPy \citep{Virt20scipy}, and NASA's Astrophysics Data System.

TKC is supported by the `Improvement on Competitiveness in Hiring New Faculties' Funding Scheme (4937210-4937211-4937212), the Direct Grant projects (4053662,4443786,4053719) from the Chinese University of Hong Kong, and the Research Grants Council (RGC) Early Career Scheme (24301524).

The calculations were performed on the Chinese University of Hong Kong (CUHK) Central High-Performance Computing Cluster. We thank Edward So, Helen Chan, Anny Cheung, and Nicky Leung for their assistance.

\end{acknowledgments}

\clearpage

\appendix

\section{Numerical Limits}
\label{app:trusted_ranges}

Table~\ref{tab:trusted_ranges} summarizes the mass, redshift, radius, and wavenumber ranges used for quantitative comparisons. These ranges are set by particle counts, progenitor completeness, radial convergence, finite box size, and mesh resolution.

\begin{table*}[t]
\caption{Mass, redshift, radial, and wavenumber ranges used for quantitative comparisons. Numerical statements use the listed ranges; some figures also show measurements outside them.}
\label{tab:trusted_ranges}
\centering
\begingroup
\setlength{\tabcolsep}{3pt}
\begin{ruledtabular}
\begin{tabular}{@{}llll@{}}
\tabcell{0.18\textwidth}{Statistic} & \tabcell{0.17\textwidth}{Quantity} & \tabcell{0.20\textwidth}{Quantitative range} & \tabcell{0.36\textwidth}{Interpretation note} \\
\colrule
\tabcell{0.18\textwidth}{FOF halo mass function} & \tabcell{0.17\textwidth}{\(M_{\rm FOF}\)} & \tabcell{0.20\textwidth}{\(M_{\rm FOF}\ge10^8\,M_\odot\)} & \tabcell{0.36\textwidth}{About 50 particles in the fiducial runs; the gray band marks the interval down to the nominal 20-particle threshold. Appendix~\ref{app:fof_hmf_resolution} gives the PL resolution and volume test.} \\
\tabcell{0.18\textwidth}{\(M_{200c}\) mass-function comparison} & \tabcell{0.17\textwidth}{\(M_{200c}\)} & \tabcell{0.20\textwidth}{\(M_{200c}\ge2.0\times10^8\,M_\odot\)} & \tabcell{0.36\textwidth}{\textsc{SOAP} \texttt{SO/200\_crit} catalogs require a per-halo dark matter particle count \(N_{\rm DM}\ge100\), close to \(1.9\times10^8\,M_\odot\).} \\
\tabcell{0.18\textwidth}{Halo bias} & \tabcell{0.17\textwidth}{\(b_{\rm hm}\), distinct SO \(M_{200m}\)} & \tabcell{0.20\textwidth}{\(k=0.25\)--\(0.60\) (\(25\,h^{-1}{\rm Mpc}\) box) and \(0.03\)--\(0.10\) (\(256\,h^{-1}{\rm Mpc}\) box), in \(h\,{\rm Mpc}^{-1}\)} & \tabcell{0.36\textwidth}{At least 100 particles per halo and 200 halos per 0.30-dex bin. The lowest selected bin edges are about \(3.7\times10^8\,M_\odot\) (\(25\,h^{-1}{\rm Mpc}\) box) and \(3.7\times10^{11}\,M_\odot\) (\(256\,h^{-1}{\rm Mpc}\) box). See Sec.~\ref{subsec:halo_bias}.} \\
\tabcell{0.18\textwidth}{Half-mass assembly} & \tabcell{0.17\textwidth}{\(M_{\rm FOF}(z=0)\), \(z_{1/2}\)} & \tabcell{0.20\textwidth}{Quoted trends use \(M_{\rm FOF}(z=0)\gtrsim10^9\,M_\odot\)} & \tabcell{0.36\textwidth}{Each halo is followed through its \texttt{TrackId}. Missing snapshots are not filled, and the recorded FOF mass history is not forced to increase monotonically.} \\
\tabcell{0.18\textwidth}{Median mass-assembly history} & \tabcell{0.17\textwidth}{\(M_{\rm FOF}(z=0)\), median \(M_{\rm FOF}(z)\)} & \tabcell{0.20\textwidth}{Quantitative use: \(M_0\ge10^9\,M_\odot\), \(z\le6\)} & \tabcell{0.36\textwidth}{Halos are selected at \(z=0\) and followed through \texttt{TrackId}. Only detected progenitors enter each median. At least \(90\%\) of each selected sample is detected up to \(z=5.50\) (\(83.6\%\) for PL at \(z=6.15\)).} \\
\tabcell{0.18\textwidth}{Direct radial halo density profiles} & \tabcell{0.17\textwidth}{Particle radial profiles in \(M_{200m}\) bins} & \tabcell{0.20\textwidth}{Plotted bins use \(10^{10}\)--\(10^{11.5}\,M_\odot\)} & \tabcell{0.36\textwidth}{Profiles are measured directly from simulation particles and compared with NFW profiles whose concentrations are set by the D19 relation; the gray region marks radii that do not satisfy the plotted convergence criterion.} \\
\tabcell{0.18\textwidth}{Concentration--mass relation} & \tabcell{0.17\textwidth}{\(M_{200c}\), \(c_{200c}\)} & \tabcell{0.20\textwidth}{Plotted points require \(N_{\rm DM}\ge100\); model comparisons use bins entirely above \(1000\) particles (\(1.89\times10^9\,M_\odot\))} & \tabcell{0.36\textwidth}{We require \(0<c_{200c}<500\). Quoted resolved low-mass ratios use \(10^{9.5}\)--\(10^{10}\,M_\odot\) (where \(r_s>\epsilon_{\rm Pl}\) in \BTKPone{}); \(10^9\)--\(10^{9.5}\,M_\odot\) crosses the 1000-particle scale.} \\
\tabcell{0.18\textwidth}{Nonlinear matter power spectrum} & \tabcell{0.17\textwidth}{\(P(k)\), \(P_{\rm BT}/P_{\rm PL}\)} & \tabcell{0.20\textwidth}{\(2.51\lesssim k/(h\,{\rm Mpc}^{-1})\lesssim64.3\) in the \(25\,h^{-1}{\rm Mpc}\) box} & \tabcell{0.36\textwidth}{Phase-pair-averaged spectra using \(1024^3\) interlaced PCS with \(\mathrm{sinc}^{-4}\) deconvolution; BT/PL is formed within the same box. The displayed interval is \(10k_{\rm f}\le k\le0.50k_{\rm Ny}\), with \(k_{\rm f}=2\pi/L_{\rm box}\). Low-redshift, low-\(k\) values (\(z=0\), \(k\le5\,h\,{\rm Mpc}^{-1}\)) show finite-box effects relative to the \(256\,h^{-1}{\rm Mpc}\) runs, and high-\(k\) \BTKPone{} convergence is cross-checked against the \(5\,h^{-1}{\rm Mpc}\) box (\(\sim10\%\) near \(k\simeq64\,h\,{\rm Mpc}^{-1}\)).} \\
\end{tabular}
\end{ruledtabular}
\endgroup
\end{table*}

We estimate the Gaussian finite-mode uncertainty for one linear power spectrum using \citeauthor{Takahashi2008FiniteModes}'s mode-count approximation \citep{Takahashi2008FiniteModes},
\begin{equation}
N_{\rm mode}(k)=\frac{L_{\rm box}^{3}k^2\Delta k}{2\pi^2},
\qquad
\frac{\sigma_P}{P}=\left(\frac{2}{N_{\rm mode}N_{\rm real}}\right)^{1/2}.
\label{eq:finite_mode_power_error}
\end{equation}
Here \(\Delta k\) is the bin width, \(N_{\rm mode}\) is the estimated number of Fourier modes, \(N_{\rm real}\) is the number of independent realizations (\(N_{\rm real}=1\) for a single run), and \(\sigma_P/P\) is the fractional \(1\sigma\) uncertainty. However, Eq.~\eqref{eq:finite_mode_power_error} does not directly represent the errors in Sec.~\ref{subsub:PS}, since we average the two phase-paired spectra to cancel terms that change sign under phase inversion \citep{Pontzen2016Inverted}.

\section{FOF Mass-Function Resolution and Volume Check}
\label{app:fof_hmf_resolution}

\begin{figure*}[tbp]
    \centering
    \includegraphics[width=\textwidth]{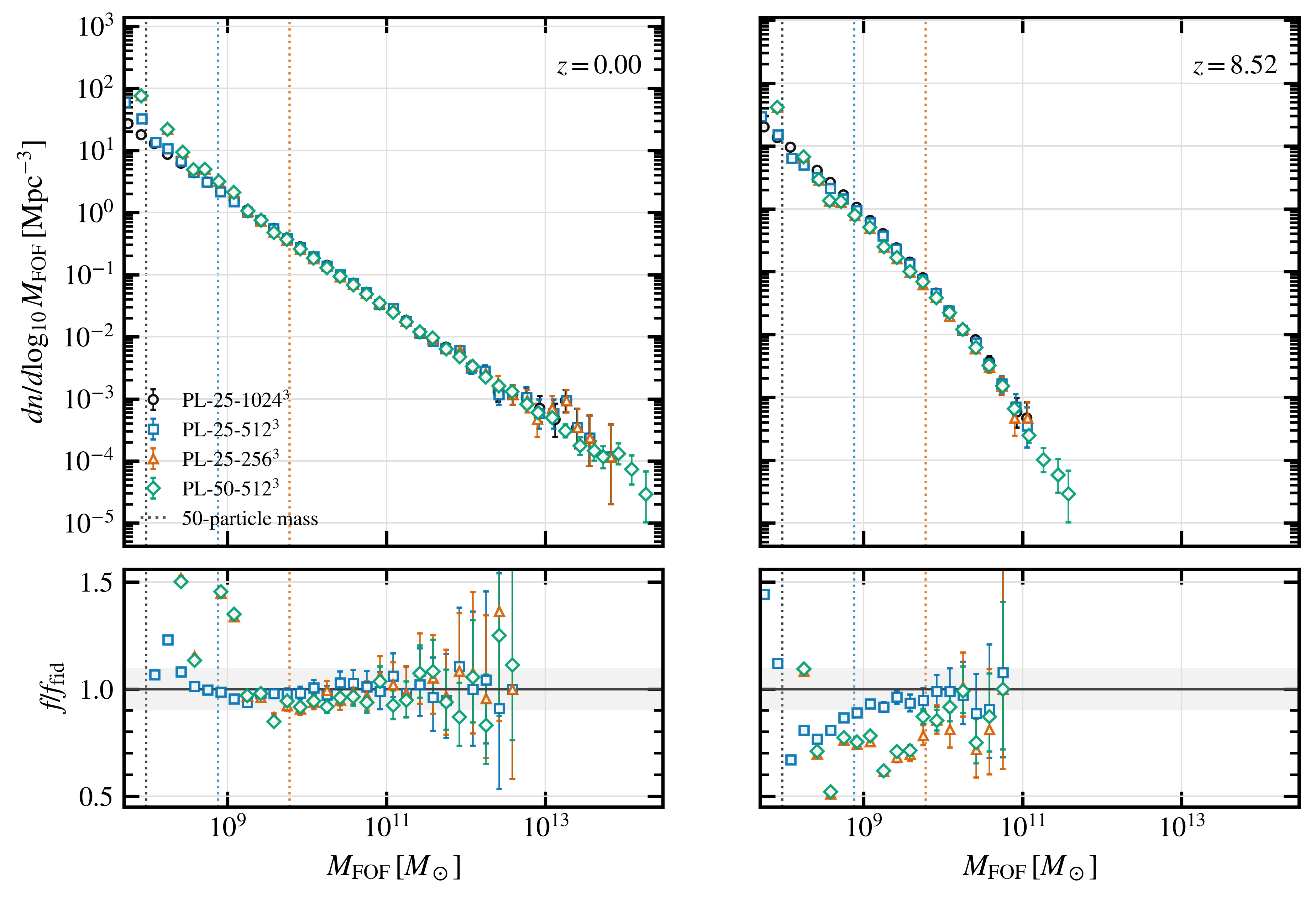}
    \caption{FOF halo-mass-function resolution and volume test for the PL simulations. Upper panels show the Warren-corrected FOF mass functions at \(z=0\) and \(z=8.52\) for the fiducial PL-25-\(1024^3\) run, same-volume lower-resolution PL-25-\(512^3\) and PL-25-\(256^3\) runs, and the larger PL-50-\(512^3\) run; lower panels show ratios \(f/f_{\rm fid}\) to PL-25-\(1024^3\). Error bars show exact \(1\sigma\) Poisson (upper) and Poisson-ratio (lower) intervals. Vertical dotted lines mark the 50-particle FOF mass for each resolution, and the gray band marks \(\pm10\%\).}
    \label{fig:fof_hmf_resolution}
\end{figure*}

This appendix tests the FOF halo-mass-function range against changes in mass resolution and box volume. Figure~\ref{fig:fof_hmf_resolution} compares four PL runs at \(z=0\) and \(z=8.52\). The fiducial run has \(L_{\rm box}=25\,h^{-1}{\rm Mpc}\) and \(1024^3\) particles. The same-volume resolution tests use \(512^3\) and \(256^3\) particles, while the volume test uses a \(50\,h^{-1}{\rm Mpc}\), \(512^3\) run. The \(25\,h^{-1}{\rm Mpc}\), \(256^3\) and \(50\,h^{-1}{\rm Mpc}\), \(512^3\) runs have the same particle mass, allowing a volume comparison at fixed mass resolution. Because this suite tests only the standard PL FOF mass function at \(z=0\) and \(z=8.52\), dedicated matched-volume convergence tests for the blue-tilted models, \(z>8.52\) halo counts, inner concentrations, and high-\(k\) matter power spectra remain for future work.

We use the same logarithmic bins, exact asymmetric \(1\sigma\) Poisson uncertainties, and Warren correction as in the main FOF mass-function analysis. Vertical dotted lines mark the 50-particle mass for each resolution, and the lower panels show ratios to PL-25-\(1024^3\). The reduced data and plotting script are included in the accompanying GitHub and Zenodo public-data release.

At \(z=0\), the same-volume tests agree well above each run's 50-particle mass: across common bins with at least 20 halos, PL-25-\(512^3\) and PL-25-\(256^3\) both yield a median ratio of \(0.99\) relative to PL-25-\(1024^3\) (16th--84th percentile ranges \(0.96\)--\(1.03\) and \(0.95\)--\(1.07\)). The \(50\,h^{-1}{\rm Mpc}\), \(512^3\) volume test gives a median ratio of \(0.95\) (\(0.92\)--\(1.05\)), with the wider spread reflecting finite-volume and phase differences.

At \(z=8.52\), the same-volume \(512^3\) run has a median ratio of \(0.94\) above its 50-particle mass (16th--84th percentile range \(0.90\)--\(0.98\)), while the \(256^3\) and \(50\,h^{-1}{\rm Mpc}\), \(512^3\) runs cover five common bins above their \(6.0\times10^9\,M_\odot\) 50-particle scale with median ratios of \(0.81\) and \(0.87\). Lower-resolution boxes lose high-redshift low-mass halos when their 50-particle limits enter the plotted mass range.

\section{Alternative Concentration Models}
\label{app:concentration_alternative_models}

\begin{figure*}[tbp]
    \centering
    \includegraphics[width=\textwidth]{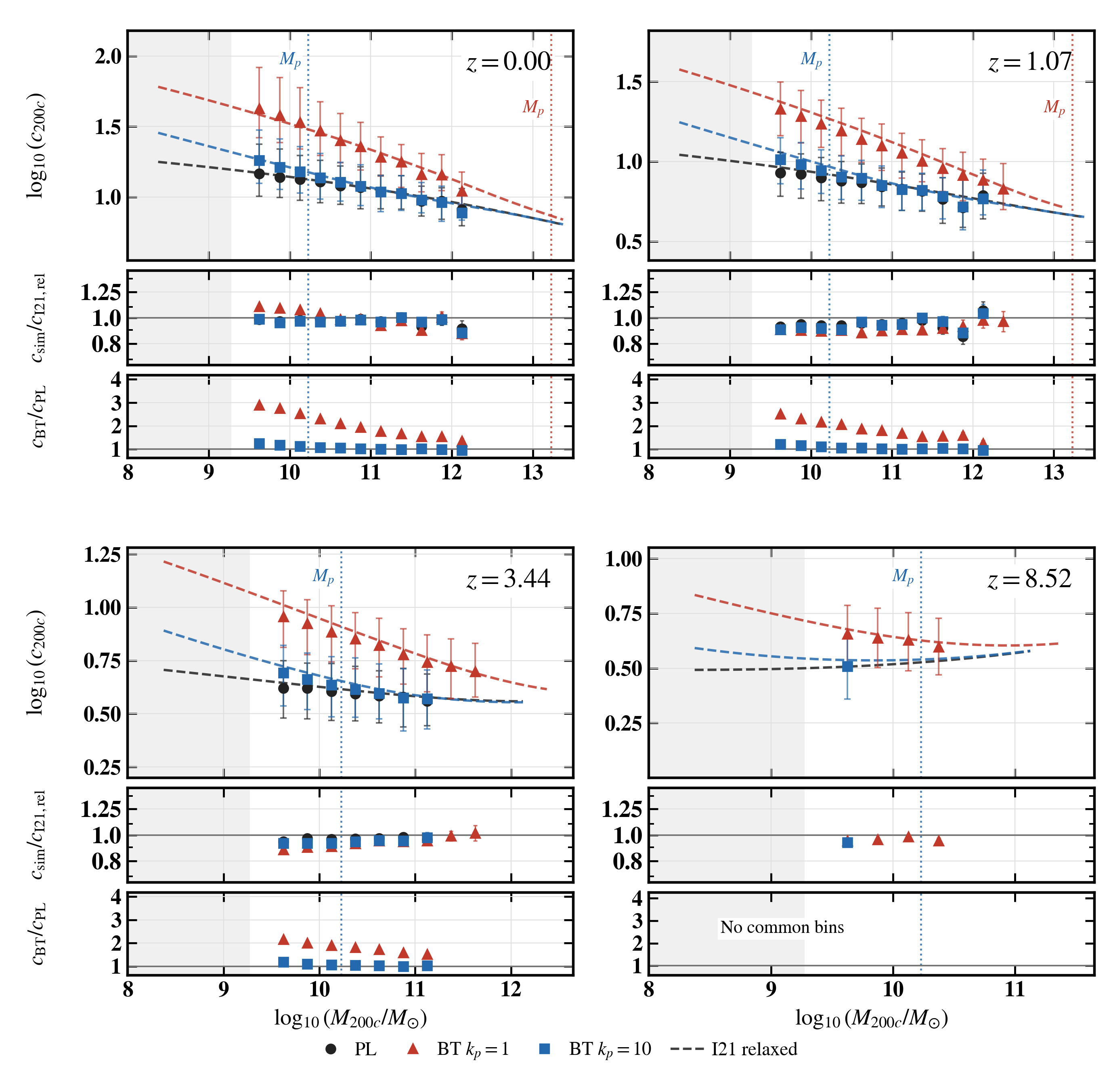}
    \caption{Concentration--mass relation for halos selected by the I21 relaxation criteria, following the top three rows of Figure~\ref{fig:concentration_comparison_d19} (omitting the scatter row), with identical error bars, 1000-particle gray shading, and \(M_p\) markers. Dashed curves show the I21 relaxed NFW-fit calibration evaluated from each input linear spectrum, requiring at least 20 selected halos per bin; at \(z=8.52\), no PL bin meets this threshold.}
    \label{fig:concentration_comparison_i21_fit}
\end{figure*}

\begin{figure*}[tbp]
    \centering
    \includegraphics[width=\textwidth]{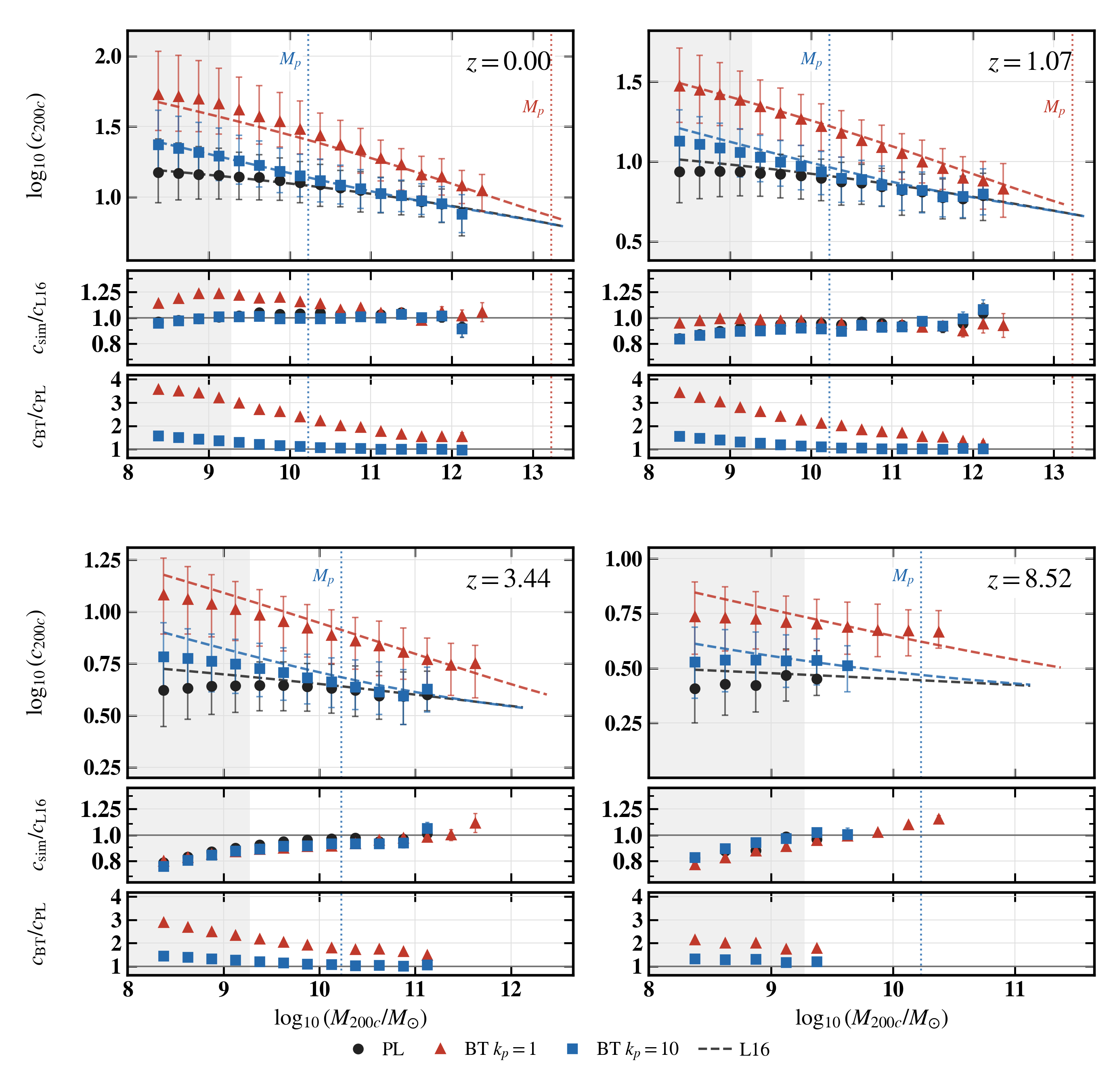}
    \caption{Concentration--mass relation for halos selected by the L16 relaxation criteria, with the same three-row layout and definitions as Figure~\ref{fig:concentration_comparison_i21_fit}. Dashed curves show the L16 prediction for each input linear spectrum, plotted for bins with at least 20 halos passing \(N_{\rm DM}\ge100\) and the L16 relaxation cut.}
    \label{fig:concentration_comparison_l16}
\end{figure*}

Figures~\ref{fig:concentration_comparison_i21_fit} and \ref{fig:concentration_comparison_l16} compare our relaxed halo samples with the I21 relaxed NFW-fit and L16 predictions, respectively. For the L16 selection, we require a normalized offset below \(0.1\) between the center of mass inside \(R_{200c}\) and the most-bound particle. We also require that the lookback time to half-mass assembly satisfy \(t_{50}\ge1.25\,t_{\rm cross}\), where \(t_{\rm cross}=2R_{200c}/V_{200c}\) and \(V_{200c}=(GM_{200c}/R_{200c})^{1/2}\) \citep{Ludlow2016WDMConcentration}. We measure \(t_{50}\) from the first half-mass crossing along the main progenitor branch in \(M_{200c}\).

For the I21 selection we apply normalized center-of-mass offset \(X_{\rm off}=|\mathbf{r}_{\rm CoM}-\mathbf{r}_{\rm mb}|/R_{\rm vir}<0.07\), Peebles spin parameter \(\lambda<0.07\), and virial ratio \(2K/|W|<1.5\) (where \(K\) and \(W\) are the total kinetic and gravitational potential energies) \citep{Ishiyama2021}. We evaluate these quantities from self-bound particles within the reconstructed virial sphere (\(R_{\rm vir}\)) around each \textsc{SOAP} center using a spherical-shell potential.

Across the 95 common bins (out of 96) above the 1000-particle scale containing at least 20 relaxed halos under both criteria, the median absolute fractional differences for D19, I21 relaxed, and L16 are \(5.2\%\), \(5.7\%\), and \(4.9\%\), respectively, for the L16 selection. They are \(5.3\%\), \(4.9\%\), and \(6.8\%\) for the I21 selection. The I21 relaxed fit also gives the smallest median difference when all particles within \(R_{\rm vir}\) enter the relaxation calculation.

For the full halo sample at \(z=0\), the median of the binned ratios to the I21 all-halo NFW fit over \(10^9\le M_{200c}/M_\odot<10^{9.5}\) is \(0.96\) for PL, \(1.23\) for \BTKPone{}, and \(1.12\) for \BTKPten{}.

% ====== bib ====== %
\bibliography{main}

\end{document}